\documentclass[10pt,a4paper,reqno]{amsart}

\usepackage[utf8]{inputenc}
\usepackage[T1]{fontenc}
\usepackage{mathpazo}
\usepackage{amssymb}
\usepackage{microtype}
\usepackage[a4paper,textwidth=15cm,textheight=23cm,hcentering,vmarginratio=1:1]{geometry}
\usepackage{mathtools}
\usepackage{booktabs}
\usepackage{array}
\usepackage{enumitem}
\usepackage{xcolor}
\usepackage[colorlinks=true,linkcolor=blue!60!black,citecolor=green!40!black,urlcolor=blue!60!black]{hyperref}
\usepackage[capitalise,noabbrev]{cleveref}
\usepackage{xurl}

\hypersetup{pdftitle={M2-branes from algebras},pdfauthor={Mathew Bullimore}}

\numberwithin{equation}{section}

\makeatletter
\renewcommand\paragraph{\@startsection{paragraph}{4}{\z@}{.5\linespacing\@plus.7\linespacing}{-.5em}{\normalfont\bfseries}}
\makeatother

\newcommand{\C}{\mathbb{C}}
\newcommand{\Z}{\mathbb{Z}}
\newcommand{\PP}{\mathbb{P}}
\newcommand{\poch}[2]{(#1;#2)_\infty}
\newcommand{\cM}{\mathcal{M}}
\newcommand{\cN}{\mathcal{N}}
\newcommand{\cI}{\mathcal{I}}
\DeclareMathOperator{\Sym}{Sym}
\newcommand{\rep}[1]{\mathbf{#1}}
\newcommand{\TN}{T_N}
\newcommand{\Vp}{V_{+}}
\newcommand{\Vm}{V_{-}}

\title[M2-branes from algebras]{M2-branes from algebras}
\author{Mathew Bullimore}
\address{Department of Mathematical Sciences, Durham University, Durham DH1 3LE, UK}
\email{mathew.r.bullimore@durham.ac.uk}

\begin{document}

\begin{abstract}
We propose a new dual description of $N$ coincident M2-branes with manifest $\mathfrak{su}(4)$ flavour symmetry. The interacting sector of the membranes is the infrared limit of a three-dimensional $\mathcal N=2$ sigma model into a smooth moduli stack of commutative algebras of rank $N$ with a choice of four elements.
The positions of $N$ membranes are the same data as such an algebra, the functions on $N$ points, with the transverse coordinates as the four elements. The flavour symmetry rotates them, so no transverse directions are singled out.
For $N\le5$ we realise the sigma model concretely as a gauge theory, with a monopole superpotential and no Chern--Simons terms. The flavour symmetry acts linearly on the elementary fields, and the positions of the membranes are composite.
We argue that the moduli space of vacua of the gauge theory is the space of relative positions of $N$ identical membranes. The superconformal index of the gauge theory agrees, to the orders we have computed, with that of the ABJM and ADHM theories once their free sector is divided out. With generic real masses, the number of massive vacua we find is the number of partitions of $N$.
\end{abstract}
\maketitle

\setcounter{tocdepth}{1}
\tableofcontents

\section{Introduction}
\label{sec:intro}

The low-energy theory of $N$ coincident M2-branes in flat space is a three-dimensional $\cN=8$ superconformal field theory. The Lagrangians that have been proposed for this theory make at least $\cN=2$ supersymmetry manifest. The
R-symmetry algebra $\mathfrak{so}(8)$ of the superconformal field theory contains an $\mathfrak{su}(4)$ subalgebra that commutes with the $\cN=2$ supersymmetry algebra, and is a flavour symmetry from its point of view. It acts on the transverse
$\C^4$, whose coordinates $x_1,\dots,x_4$ transform in the representation $\rep4$ and have R-charge $\tfrac12$.

Two descriptions are standard for every $N$, and each makes manifest a subalgebra of $\mathfrak{su}(4)$, of maximal rank:
\begin{itemize}[itemsep=4pt,topsep=6pt,parsep=0pt,leftmargin=2em]
\item \emph{The ABJM theory} \cite{Aharony:2008ug} manifests the subalgebra $\mathfrak{su}(2)\oplus\mathfrak{su}(2)\oplus\mathfrak{u}(1)$, under which the coordinates $x_1,\dots,x_4$ transform as $\rep4\to(\rep2,\rep1)_{1}\oplus(\rep1,\rep2)_{-1}$. The two doublets are elementary fields.
\item \emph{The ADHM theory} \cite{Kapustin:2010xq,Bashkirov:2010kz} manifests the subalgebra $\mathfrak{su}(2)\oplus\mathfrak{u}(1)\oplus\mathfrak{u}(1)$, under which the coordinates transform as $\rep4\to\rep2_{(0,1)}\oplus\rep1_{(1,-1)}\oplus\rep1_{(-1,-1)}$. The doublet is an elementary field, and the two singlets are monopole operators.
\end{itemize}
Each description singles out some of the transverse directions.

The centre of mass of the membranes decouples. The low-energy theory is therefore expected to be a product of a free sector, which is four chiral multiplets, and an interacting sector $\TN$
\cite{Bashkirov:2010kz,Bashkirov:2012rf}. The moduli space of $\TN$ is the space of relative positions of $N$ identical membranes. For $N=2$ and $N=3$ the theory $\TN$ has also been related to Bagger--Lambert--Gustavsson theories \cite{Bagger:2007jr,Gustavsson:2007vu} at low Chern--Simons level, in which $\mathfrak{so}(8)$ is manifest \cite{Bashkirov:2012rf,Agmon:2017lga}.

In this paper we propose a general construction of $\TN$, for every $N$, in which $\mathfrak{su}(4)$ is manifest: $\TN$ is the infrared limit of an $\cN=2$ sigma model whose target is a smooth moduli stack of commutative algebras of rank $N$ with a choice of four elements.

For $N\le5$ we realise the sigma model concretely as a gauge theory, in which $\mathfrak{su}(4)$ acts linearly on the elementary fields. The gauge theories are Lagrangian theories with one qualification: the superpotential is a sum of two monopole operators, which are not polynomials in the elementary fields. Each theory is thus
defined as the deformation of a Lagrangian gauge theory by these operators.

\paragraph{The idea.}
In our description the positions of the membranes are not elementary fields, but are encoded in an algebra. A set of $N$ points in $\C^4$ is the same data as a commutative algebra of rank (that is, dimension) $N$, the functions on the $N$ points, together with four of its elements, the coordinates $x_i$. This description treats all transverse directions alike, and it does not label the membranes.

The simplest example is two membranes, with their centre of mass at the origin. The functions on two points are spanned by the constant function $1$ and a function $w$ that takes opposite values at the points.
Its square takes the same value at both, so $w^2=\varphi$ is a constant, and this one number fixes the product. The coordinates also take opposite values at the two points, so they are multiples of $w$, $x_i=Q_i\,w$. Since $w$ takes the values
$\pm\sqrt{\varphi}$, the membranes are at
\begin{equation}
\label{eq:twomembranes}
x_i \;=\; \pm\, Q_i\,\sqrt{\varphi} .
\end{equation}
The positions do not depend on the normalisation of $w$. Rescaling it is a complexified $U(1)$ gauge symmetry, under which $Q_i$ has charge $1$ and $\varphi$ has charge $-2$. This suggests a $U(1)$ gauge theory with four chiral multiplets $Q_i$ and one chiral multiplet $\varphi$.

In general the positions are the joint eigenvalues of four matrices of size $N$, which represent multiplication by the $x_i$. The matrices commute because the algebra is commutative, and no vacuum equation is needed to impose this. This avoids an obstacle: if the four matrices were elementary fields, their commutators would be in the $\rep6$ of $\mathfrak{su}(4)$ and could not be set to zero by an $\mathfrak{su}(4)$-invariant superpotential of these fields alone.

\paragraph{The proposal.}
We can now state the proposal in more detail. For every $N$, the target of the sigma model parametrises commutative algebras of rank $N$ with four elements $x_i$, up to translations of the $x_i$, which remove the centre of mass. The symmetry $\mathfrak{su}(4)$ rotates the four elements.

The moduli space of positions is singular where membranes coincide. The target is instead required to be a smooth stack, which includes the additional massless degrees of freedom at the singularities: the gauge fields that are unbroken there, and the matter charged
under them.

\paragraph{The gauge theories.}
For $N=2,3,4,5$ the concrete realisation of the sigma model is an $\cN=2$ gauge theory with
\begin{itemize}[itemsep=4pt,topsep=6pt,parsep=0pt,leftmargin=2em]
\item four chiral multiplets $Q_1,\dots,Q_4$, in the $\rep4$ of $\mathfrak{su}(4)$ and in an $(N-1)$-dimensional representation $V$ of the gauge group;
\item one chiral multiplet $\varphi$, neutral under $\mathfrak{su}(4)$, in a tensor representation, which encodes the product of the algebra;
\item no Chern--Simons term, and the superpotential
\begin{equation}
\label{eq:W}
W\;=\;\Vp+\Vm
\end{equation}
of two monopole operators.
\end{itemize}
The gauge groups and representations are in \cref{tab:theories}.
\begin{table}[htp]
\centering
\renewcommand{\arraystretch}{1.3}
\begin{tabular}{clll}
\toprule
$N$ & gauge group $G_N$ & $Q_1,\dots,Q_4$ & $\varphi$ \\
\midrule
$2$ & $U(1)$ & charge $+1$ & charge $-2$ \\
$3$ & $U(2)$ & $V$ & $\Sym^3 V^* \otimes \det V$ \\
$4$ & $\{(g,h)\in U(3)\times U(2) : \det g = \det h\}$ & $V$ & $\Sym^2 V^* \otimes M$ \\
$5$ & $\{(g,h)\in U(4)\times U(5) : \det g = (\det h)^2\}/\Z_2$ & $V$ & $V^* \otimes \Lambda^2 M$ \\
\bottomrule
\end{tabular}

\medskip
\caption{The proposed theories: the gauge group and the representations of the chiral multiplets. $V$ and $M$ are
the fundamental representations of the first and the second unitary factor.}
\label{tab:theories}
\end{table}

The superpotential is an essential part of what we mean by a sigma model into a smooth stack. Without it the gauge theory has additional Coulomb vacua, which are not points of the target, and two abelian flavour symmetries that $\TN$ does not have. The superpotential \eqref{eq:W} breaks the two symmetries, and we argue that it removes the additional vacua. It also fixes the R-charges: $W$ has R-charge two exactly when the positions have R-charge $\tfrac12$, as they should.

\paragraph{The results.}
We compare the gauge theories with what is expected of $\TN$.
\begin{itemize}[itemsep=4pt,topsep=6pt,parsep=0pt,leftmargin=2em]
\item \emph{Symmetry.} The flavour symmetry algebra is exactly $\mathfrak{su}(4)$, and the group that acts faithfully is the one expected from $\cN=8$ supersymmetry.
\item \emph{Moduli space.} The expectation values of the chiral multiplets form the space of relative positions, and we give evidence that there are no other vacua. Where membranes coincide, we find the gauge group and the massless matter of the theories of fewer membranes.
\item \emph{Operators.} The superconformal index contains the chiral operators expected from the moduli space, in the expected $\mathfrak{su}(4)$
representations. For $N=2,3,4$ it agrees, in an expansion to finite order, with the index of the ABJM theory at level one once the free sector is divided out.
It agrees in the same way with the index of the ADHM theory, with all $\mathfrak{su}(4)$ fugacities included. For $N=5$ we count operators, under an assumption, and find agreement with the ADHM theory at the first orders.
\item \emph{Massive vacua.} With generic real masses in $\mathfrak{su}(4)$, $\TN$ should have one vacuum for each partition of $N$. The vacuum equations have $2,3,5$ solutions for $N=2,3,4$, and a
numerical search finds $7$ for $N=5$. These are the expected numbers, and they are found only with the superpotential. At small masses the vacua correspond one to one to the irreducible representations of the symmetric group $S_N$, which explains the number.
\end{itemize}
These are tests, and we do not derive the dualities.

\paragraph{Beyond five membranes.}
The construction of the gauge theory starts in the same way for every $N$. The gauge group is $U(N-1)$, with four $Q_i$ in the fundamental representation, and the product of the algebra is a field with values in a cone $X_N$. For $N=2,3$ this cone is a vector space, and the field is the chiral multiplet $\varphi$.

For $N\ge4$ the cone is singular, and the theory still has to be defined at the singular points. For $N=4,5$ the product can be written in terms of a tensor on which there is no condition. This tensor is the chiral multiplet $\varphi$, and it comes with a second factor in the gauge group. For $N\ge6$ we know no such description, and finding a suitable smooth stack is the main open problem.

\paragraph{Plan.}
\Cref{sec:membranes} describes the moduli space of $N$ membranes in terms of commutative algebras, for every $N$, and states the proposal.
\Cref{sec:theories} builds the gauge theories from it, and studies their monopole superpotential, vacua and symmetries.
\Cref{sec:index} contains the superconformal index and \cref{sec:vacua} the massive vacua. \Cref{sec:discussion} discusses what is missing for $N\ge6$. \Cref{app:algebras} collects the facts about commutative algebras
of rank $N\le5$ that are used, and \cref{app:monopoles} the charges of the monopole operators.

\paragraph{Use of AI}
Claude (Anthropic) was used extensively as a research assistant throughout this work. The author is responsible for the content of the paper.
\section{Points and algebras}
\label{sec:membranes}

The positions of $N$ membranes in the transverse $\C^4$ are the same data as a commutative algebra together with a choice of four of its elements. In this
section we recover the positions of the membranes as eigenvalues, and describe the moduli space of such data. We then ask what happens where membranes
coincide. This part is geometry: it holds for every $N$ and does not involve a gauge theory. At the end we state the proposal for $\TN$, from which the
theories of \cref{sec:theories} are built.

\subsection{Positions from algebras}
\label{sec:positions}

Consider $N$ membranes at distinct points of the transverse $\C^4$. The functions on the $N$ points form a commutative algebra $A$ of rank $N$, and the coordinates of $\C^4$ give four elements
$x_1,\dots,x_4$ of $A$. Conversely, the algebra and the four elements determine the positions, as we show below. We also allow $A$ to be a limit of such algebras, which can arise when points collide.

Every commutative algebra $A$ of rank $N$ splits as $\C\oplus V$, the constants and the elements of trace zero. The space $V$ has dimension $N-1$.
The translations $x_i\to x_i+c_i$ can be used to set the traces of the $x_i$ to zero, which puts the centre of mass at the
origin. The four elements $x_i$ are then four vectors $Q_i$ in $V$. What remains is the product, which for $u,v\in V$ has the form
\begin{equation}
\label{eq:product}
u\cdot v \;=\; \beta(u,v)+m(u,v) ,\qquad \beta(u,v)\in\C ,\quad m(u,v)\in V .
\end{equation}

Let $Y_i$ be the operator of multiplication by $Q_i$ on $A$. In the splitting $\C\oplus V$ it is
\begin{equation}
\label{eq:Y}
Y_i \;=\; \begin{pmatrix} 0 & \beta(Q_i,\,\cdot\,) \\ Q_i & m(Q_i,\,\cdot\,) \end{pmatrix} ,\qquad i=1,\dots,4 .
\end{equation}
These are four traceless $N\times N$ matrices, and they commute,
\begin{equation}
\label{eq:Ycommute}
[Y_i,Y_j]=0 ,
\end{equation}
because the product is commutative and associative.

For $N$ distinct points the $Y_i$ are diagonal in the basis of functions supported at one point. Their eigenvalues are the values of $Q_i$ at the points,
\begin{equation}
\label{eq:positions}
x_i^{\alpha} \;=\; \ell_\alpha(Q_i),\qquad \alpha=1,\dots,N,
\end{equation}
where $\ell_\alpha$ is the linear form on $V$ that gives the value at the point $\alpha$. The eigenvalues satisfy $\sum_\alpha x_i^\alpha=0$. So the joint eigenvalues of the $Y_i$ are the positions of the
membranes relative to their centre of mass, and we interpret the $Y_i$ as the transverse scalars.

For $N=2$ the space $V$ is spanned by one vector $w$. Then $m$ vanishes, because $w$ has trace zero, and the product is one number, $w^2=\varphi$. The four vectors are $Q_i\,w$, where $Q_i$ is now a number, and
\begin{equation}
\label{eq:Ytwo}
Y_i \;=\; Q_i\begin{pmatrix} 0 & \varphi \\ 1 & 0\end{pmatrix} ,
\end{equation}
with eigenvalues $x_i^\pm=\pm\,Q_i\sqrt\varphi$. In the limit $\varphi\to0$ the two points coincide.

\subsection{The moduli space}
\label{sec:modulispace}

We now show that the moduli space of algebras with four elements is the space of relative positions. Isomorphic data are identified, so the moduli space is
\begin{equation}
\label{eq:moduliA}
M_N \;=\; \big\{\,(A;x_1,\dots,x_4)\ :\ A\ \text{a commutative algebra of rank}\ N,\ \ x_i\in A\,\big\}\,\big/\,
x_i\sim x_i+c_i ,
\end{equation}
where $A$ is as in \cref{sec:positions}, and the constants $c_i\in\C$ remove the centre of mass. As usual for a moduli space, data on which all invariant functions agree
are the same point of $M_N$.

With the centre of mass at the origin, the data are the product and the four vectors $Q_i$. An invariant function is a polynomial in their components that does not depend on the choice of basis of $V$. By continuity it is determined by its values when $A$ is the algebra of functions on $N$ distinct points, since all other algebras are limits. For such $A$ a change of basis brings the product to that of $\C^N$, and the invariant function becomes a polynomial in the positions. The changes of basis that preserve the product of $\C^N$ are the permutations of the points, so this polynomial is invariant under $S_N$. Conversely, the symmetric polynomials in the positions are generated by the sums \cite[Proposition 2.1]{Domokos}
\begin{equation}
\label{eq:traces}
\sum_\alpha x_{i_1}^\alpha\cdots x_{i_k}^\alpha \;=\; \operatorname{tr}\,Y_{i_1}\cdots Y_{i_k} ,
\end{equation}
and the traces are invariant functions, defined for every algebra. So the invariant functions are exactly the symmetric polynomials in the positions, and
\begin{equation}
\label{eq:moduli}
M_N \;=\; \C^{4(N-1)}/S_N ,
\end{equation}
the space of relative positions of $N$ identical points in $\C^4$.

This is as expected from the ABJM theory. At level one its moduli space is $\Sym^N(\C^4)$ \cite{Aharony:2008ug}, which includes the centre of mass:
\begin{equation}
\label{eq:symN}
\Sym^N(\C^4) \;=\; \C^4\times\big(\C^{4(N-1)}/S_N\big) .
\end{equation}

The traces \eqref{eq:traces} give invariants quadratic in the $Q_i$ for every $N$, and cubic ones for $N\ge3$. For $N=2$ all invariant functions are generated by the ten traces $\operatorname{tr}Y_iY_j=2\varphi\,Q_iQ_j$. They form a symmetric matrix of rank at most one, and the space of
such matrices is $\C^4/\Z_2$.

\subsection{Coincident membranes}
\label{sec:degenerate}

The moduli space \eqref{eq:moduli} records only the positions. The algebra contains more where membranes coincide. For $N=2$ the
membranes coincide when all $\varphi\,Q_iQ_j$ vanish, and there are three ways for this to happen: $Q_i=0$ with $\varphi\neq0$, where the algebra is still $\C^2$ but the coordinates take the same values at both points; $\varphi=0$ with some $Q_i\neq0$; and $\varphi=Q_i=0$. All three are the same point of $M_2$. In the last case the
algebra with its four elements has a continuous symmetry, the rescaling of $w$.

This illustrates the first of two phenomena that the moduli space does not see:
\begin{enumerate}[itemsep=4pt,topsep=6pt,parsep=0pt,leftmargin=2em]
\item \emph{Symmetries.} When membranes coincide, the algebra with its four elements can acquire a continuous group of symmetries, for
every $N\ge2$.
\item \emph{Singularities.} For $N\ge4$ the space of products on a fixed vector space, called $X_N$ below, is itself singular, even before we divide by changes of basis.
\end{enumerate}

\paragraph{Symmetries.}
Let the membranes form coincident sets of sizes $n_1,\dots,n_k$, at distinct positions. The most degenerate algebra with these positions is
\begin{equation}
\label{eq:degenerate}
A \;=\; \prod_{a=1}^{k}\,\big(\C\oplus V_a\big),\qquad \dim V_a=n_a-1 ,
\end{equation}
where the product of any two elements of $V_a$ is zero, and each $x_i$ is constant on each factor. Every algebra with four elements at these positions degenerates to this one. The symmetries that preserve
the four elements form the group $\prod_aGL(V_a)$.

An algebra close to this one is again a direct product of $k$ algebras, of ranks $n_1,\dots,n_k$. So near this point the data are those of the $k$ smaller sets of membranes,
together with their relative positions. In this sense the description of $N$ membranes contains those of fewer membranes.

\paragraph{Singularities.}
Let $X_N$ be the space of products on the fixed vector space $\C\oplus V$ that make it the
algebra of functions on $N$ points, or a limit of such algebras, with unit $1\in\C$ and with $V$ the elements of trace zero. For distinct points these products
form one orbit of $GL(V)$, the changes of basis of $V$, and the stabiliser is $S_N$ (see \cite[Theorem 6.3]{Poonen}, where the unit is not fixed). Adding the limits, we have
\begin{equation}
\label{eq:XN}
X_N \;=\; \overline{GL(V)/S_N}\ .
\end{equation}
Since $S_N$ is finite, $X_N$ has the same dimension as $GL(V)$,
\begin{equation}
\label{eq:dimXN}
\dim X_N \;=\; (N-1)^2 .
\end{equation}
Here the closure is taken in the vector space of pairs $(\beta,m)$. The space $X_N$ is a cone: the scalars of $GL(V)$ contract it to its apex, the algebra in which the product of
any two elements of $V$ is zero. It is a vector space for $N=2,3$ and is singular for $N\ge4$.
For $N=4$ it is the cone over the Grassmannian $\mathrm{Gr}(2,6)$ (\cref{app:quotient}). Strictly, $X_N$ is the normalisation of the closure in \eqref{eq:XN}, a technical point that can matter only at singular points.

\paragraph{The stack.}
Products related by $GL(V)$ define the same algebra, so the moduli space \eqref{eq:moduliA} is
\begin{equation}
\label{eq:MNquotient}
M_N \;=\; \big(X_N\times V^{\oplus4}\big)\big/\!\!\big/GL(V) ,
\end{equation}
where the double slash means that points on which all invariant functions agree are identified.

The symmetries are kept if we pass from the quotient \eqref{eq:MNquotient} to the quotient stack, which remembers the symmetry group at each point, as a gauge
theory does. For $N\ge4$ this stack is still singular, because $X_N$ is. To capture both phenomena we look for a smooth Artin stack $\cM_N$, in our examples the quotient of a smooth space by a group, with a map to the moduli space,
\begin{equation}
\label{eq:MtoSym}
\cM_N\ \longrightarrow\ M_N ,
\end{equation}
which is an isomorphism where the positions are distinct. For $N=2,3$ the quotient stack is smooth. For $N\ge4$ the stack $\cM_N$ is not determined by $X_N$, and has to be chosen. We make this choice for $N=4,5$ in \cref{sec:content}, and do not know the right one for $N\ge6$.

\subsection{The proposal}
\label{sec:proposal}

We propose that, for every $N$, the theory $\TN$ is the infrared limit of a three-dimensional $\cN=2$ sigma model whose target is a smooth stack $\cM_N$ of
commutative algebras of rank $N$ with four elements, as in \eqref{eq:MtoSym}. The flavour symmetry $\mathfrak{su}(4)$ rotates the four elements.

The target has to be the stack $\cM_N$, and not only the space of positions $M_N$. The orbifold sigma model into
$M_N=\C^{4(N-1)}/S_N$ is a free theory with $S_N$ gauged. It misses the fields that become massless where membranes coincide. In a sigma model into a quotient stack \cite{Pantev:2005wj,Pantev:2005zs}, by contrast,
the group of the quotient is gauged. The symmetries of \cref{sec:degenerate} are then unbroken gauge symmetries, and there are massless fields charged under them.

In practice we therefore define the sigma model by a gauge theory, which we construct for $N\le5$ in the next section. A monopole superpotential is an essential part of this definition. Without it the gauge theory has additional sectors, with vacua that are not points of $\cM_N$.
\section{The gauge theories}
\label{sec:theories}

We now turn the proposal of \cref{sec:proposal} into gauge theories. The geometry of \cref{sec:membranes} suggests the gauge group and the matter, which we describe first. We then add the superpotential, which completes the definition. Finally we compare the vacua and the symmetries of these theories with those expected of $\TN$.

\subsection{Gauge group and matter}
\label{sec:general}
The moduli space of commutative algebras with four elements is the quotient \eqref{eq:MNquotient} of $X_N\times V^{\oplus4}$ by $GL(V)$. To translate it into a gauge theory, we parametrise the numerator by chiral fields and replace the quotient by a vector multiplet. For every $N$ this gives
\begin{itemize}[itemsep=4pt,topsep=6pt,parsep=0pt,leftmargin=2em]
\item gauge group $U(N-1)$, with no Chern--Simons term;
\item four chiral multiplets $Q_i$ in the fundamental representation $V$;
\item a chiral field with values in the cone $X_N$.
\end{itemize}
The expectation value of the last field is the product of the algebra. Together with the $Q_i$ it determines the matrices $Y_i$ of \eqref{eq:Y}, whose joint eigenvalues are the positions of the membranes.

For $N=2,3$ the cone $X_N$ is a vector space, of dimension one and four respectively. The field with values in it is then an ordinary chiral multiplet $\varphi$, and the gauge group and the matter are completely specified. We write $e_a$ for the weights of $V$.

\paragraph{Two membranes.}
The gauge group is $U(1)$, which rescales the element $w$ of \cref{sec:positions}. The $Q_i$ have charge $1$. The product $w^2=\varphi$ is a quadratic form on the one-dimensional $V$, so $\varphi$ has weight $-2e_1$, that is, charge $-2$.

\paragraph{Three membranes.}
The gauge group is $U(2)$, and $\varphi$ is a cubic form on the two-dimensional $V$ with values in $\det V$. A general $\varphi$ has three distinct roots, one for each membrane, and \cref{app:three} describes how it encodes the product. Its four components have weights
\begin{equation}
\label{eq:cubicweights}
-2e_1+e_2,\qquad -e_1,\qquad -e_2,\qquad e_1-2e_2 ,
\end{equation}
so the scalar matrices of $U(2)$ act on it with charge $-1$. The factor $\det V$ is needed for the product to transform by changes of basis of $V$ (\cref{app:characters}).

\subsection{Four and five membranes}
\label{sec:content}
For $N\ge4$ the cone $X_N$ is singular. A field with values in $X_N$ does not define a theory at the singular points, because the geometry does not say which fields are massless there. For $N=4,5$ the definition can be completed, because $X_N$ is the quotient of a vector space $\Phi_N$ of tensors by a complex group,
\begin{equation}
\label{eq:XNquotient}
X_N \;=\; \Phi_N/\!\!/K_{N,\C} ,\qquad\quad K_{4,\C}=SL(2,\C),\qquad K_{5,\C}=SL(5,\C) .
\end{equation}
We replace the field with values in $X_N$ by a tensor $\varphi\in\Phi_N$, on which there is no condition, and enlarge the gauge group accordingly.

\paragraph{The tensors.}
Let $M$ be the space $\C^2$ for $N=4$ and $\C^5$ for $N=5$, on which $K_{N,\C}$ acts. The spaces of tensors are
\begin{equation}
\label{eq:Phigroups}
\Phi_4 = \Sym^2V^*\otimes M ,\qquad\quad \Phi_5 = V^*\otimes\Lambda^2M .
\end{equation}
For $N=4$ the tensor is a pair of quadratic forms on the three-dimensional $V$, with $6\times2=12$ components. Written as a $2\times6$ matrix, it has fifteen minors of size two, which are invariant under $SL(2,\C)$. In the space $\C^{15}$ with these coordinates, $X_4$ is the cone over the Grassmannian $\mathrm{Gr}(2,6)$. The cone has dimension $9$, in agreement with \eqref{eq:dimXN}.
For $N=5$ the tensor consists of four alternating forms on the dual of $M$, with $4\times10=40$ components. The quotient has dimension $40-24=16$, again as expected. We show in \cref{app:quotient} that the quotients are $X_4$ and $X_5$, and describe in \cref{app:four,app:five} how the tensors encode the product.

In terms of the weights $e_a$ of $V$ and $f_c$ of $M$, the weights of $\varphi$ are
\begin{equation}
\label{eq:tensorweights}
\begin{aligned}
N=4:&\quad -e_a-e_b+f_c ,\qquad 1\le a\le b\le3,\quad c=1,2 ,\\
N=5:&\quad -e_a+f_c+f_d ,\qquad 1\le a\le4,\quad 1\le c<d\le5 .
\end{aligned}
\end{equation}

\paragraph{The gauge group.}
The gauge group must act on the tensor in such a way that the product transforms by the changes of basis of $V$. A pair $(g,h)$ in $GL(V)\times GL(M)$ acts on the product as the change of basis $g$ exactly when a condition on the determinants holds (\cref{app:characters}). The complexified gauge groups are
\begin{equation}
\label{eq:Ggroups}
\begin{aligned}
G_{4,\C} &= \{(g,h)\,:\,\det g=\det h\} ,\\
G_{5,\C} &= \{(g,h)\,:\,\det g=(\det h)^2\}\,/\,\Z_2 .
\end{aligned}
\end{equation}
The $\Z_2$ is generated by $(1,-1)$, which acts trivially because the tensor for $N=5$ is quadratic in $M$. Without the quotient, the subgroup that fixes a general tensor would be a double cover of the group $S_5$ of permutations of the membranes (\cref{app:orbit}), and where two membranes coincide the charges under the unbroken $U(1)$ would be doubled.

The map $(g,h)\mapsto g$ gives an extension
\begin{equation}
\label{eq:extension}
1\ \longrightarrow\ K_{N,\C}\ \longrightarrow\ G_{N,\C}\ \longrightarrow\ GL(V)\ \longrightarrow\ 1 .
\end{equation}
To see that the kernel is the group in \eqref{eq:XNquotient}, set $g=1$. For $N=4$ this leaves $\det h=1$, which is $SL(2,\C)$. For $N=5$ it leaves
$\det h=\pm1$ with $h$ and $-h$ identified. Exactly one of the two has determinant $1$, so this is $SL(5,\C)$. The gauge group $G_N$ is the compact form of $G_{N,\C}$, an extension of $U(N-1)$ by $K_4=SU(2)$ or $K_5=SU(5)$. With the four $Q_i$ in the representation $V$, as before, this gives the gauge groups and the matter of \cref{tab:theories}.

The determinant conditions remove a $U(1)$ that would act trivially on $\varphi$ and with the same non-zero charge on every $Q_i$,
\begin{equation}
\label{eq:extraU1}
(\lambda\cdot 1_3,\ \lambda^2\cdot 1_2)\quad (N=4),\qquad\qquad (\lambda^2\cdot 1_4,\ \lambda\cdot 1_5)\quad (N=5) .
\end{equation}
If it were gauged, no polynomial of positive degree in the $Q_i$ would be gauge invariant.

It is convenient to include $N=2,3$ by setting $\Phi_N=X_N$, $K_N=1$ and $G_N=U(N-1)$. In each case the tensor has as many components as the gauge group has generators,
\begin{equation}
\label{eq:dimensions}
1 = 1,\qquad 4 = 4,\qquad 12 = 9+4-1,\qquad 40 = 16+25-1 ,
\end{equation}
and a complexified gauge transformation brings a general tensor to one fixed form (\cref{app:orbit}). So where the membranes are apart the Higgs mechanism removes all of $\varphi$, and the $Q_i$ remain as the relative positions.

\paragraph{The singular points.}
The tensor supplies the fields that are massless at the singular points of $X_N$.
For $N=4$ it consists of six doublets of $SU(2)$. They break $SU(2)$ completely away from the apex of $X_4$, while at the apex $SU(2)$ is
unbroken and all six doublets are massless. For $N=5$ an $SU(2)$ is unbroken in the same way where four of the five membranes coincide and the algebra is the most degenerate one, \eqref{eq:degenerate}. At the apex of $X_5$ the whole of $SU(5)$ is unbroken.

In geometric terms, the space $X_N$ is replaced by a smooth stack $\mathcal X_N$ that remembers the unbroken group at each point, and the target of the sigma model is
\begin{equation}
\label{eq:stack}
\cM_N \;=\; \big[\,(\mathcal X_N\times V^{\oplus4})/GL(V)\,\big] \;=\; \big[\,(\Phi_N\times V^{\oplus4})/G_{N,\C}\,\big] ,\qquad\quad \mathcal X_N \;=\; [\,\Phi_N/K_{N,\C}\,] .
\end{equation}
This is the choice of smooth stack that was left open in \cref{sec:degenerate}.  For $N\ge6$ we do not know a suitable
$\mathcal X_N$ (\cref{sec:discussion}).

\subsection{The monopole superpotential}
\label{sec:monopoles}

The gauge group and the matter alone do not define the sigma model of \cref{sec:proposal}. Without a superpotential the gauge theory has additional sectors: Coulomb vacua, in which scalars of the vector multiplet have expectation values. It also has two abelian flavour symmetries, while $\TN$ is expected to have none, since $\cN=8$ supersymmetry gives only $\mathfrak{su}(4)$. What is missing is the superpotential
\begin{equation*}
W \;=\; \Vp+\Vm ,
\end{equation*}
where $V_\pm$ are bare monopole operators with the fluxes given below. The superpotential breaks the two symmetries and, as we argue in \cref{sec:moduli}, lifts the Coulomb vacua. We now find the charges of $V_\pm$, and show that $W$ also fixes the R-charges. The argument is the same for every $N$, and for $N\le5$ a direct computation in \cref{app:monopoles} gives the same result.

\paragraph{The fluxes.}
For the gauge group $U(N-1)$ of \cref{sec:general}, $V_\pm$ have magnetic flux $\pm(1,0,\dots,0)$. These are the unit fluxes of the $U(1)$ that is unbroken where two membranes coincide and the others are apart. For the theories of \cref{tab:theories} the fluxes are $\pm m_+$, with
\begin{equation}
\label{eq:fluxes}
\begin{aligned}
N=2:&\quad m_+=1,\\
N=3:&\quad m_+=(1,0),\\
N=4:&\quad m_+=(1,0,0;\,1,0),\\
N=5:&\quad m_+=(1,0,0,0;\,\tfrac12,\tfrac12,\tfrac12,-\tfrac12,-\tfrac12) .
\end{aligned}
\end{equation}
For $N=4,5$ a flux is a pair $(m;n)$, with $n$ the flux of the second factor. The determinant conditions require $\sum_am_a=\sum_cn_c$ for $N=4$ and $\sum_am_a=2\sum_cn_c$ for $N=5$. The entries are integers, but for $N=5$ the
entries of $n$ can also all be half-integral, because of the quotient by $\Z_2$.

These conditions do not determine $n$ in $m_+$. It is fixed by the same points, where two membranes coincide and the others are apart. There $K_N$ is broken completely, and the unbroken gauge group is a $U(1)$, which the map
$G_N\to U(N-1)$, the compact form of that in \eqref{eq:extension}, sends isomorphically to the $U(1)$ of the flux $(1,0,\dots,0)$. Its generator is $m_+$, up to conjugation.

\paragraph{The abelian symmetries.}
The two abelian flavour symmetries are the topological symmetry
$U(1)_J$, and an axial symmetry $U(1)_A$, the common phase rotation of the $x_i$. Combining $U(1)_A$ and the R-symmetry with gauge transformations, we can take $\varphi$ neutral under both. Let $r$ be the
R-charge of the gauge-invariant operators quadratic in the $Q_i$, and normalise $U(1)_A$ so that they have charge one. The charges are then
\begin{equation}
\label{eq:charges}
\renewcommand{\arraystretch}{1.2}
\begin{array}{c|ccc}
 & Q_i & \varphi & V_\pm\\ \hline
U(1)_J & 0 & 0 & \pm1\\
U(1)_A & \tfrac12 & 0 & -1\\
U(1)_R & \tfrac r2 & 0 & 3-r
\end{array}
\end{equation}
where the last two charges of $V_\pm$ are derived next. The positions $x_i$ have the charges of the $Q_i$.

\paragraph{The charges of the monopoles.}
The operators $V_\pm$ are gauge invariant, with R-charge $3-r$ and axial charge $-1$.
To see this, let $V_m$ be the bare monopole operator of flux $m$. In the absence of Chern--Simons terms, its R-charge and its gauge charge are \cite{Imamura:2011su,Kapustin:2011jm}
\begin{equation}
\label{eq:monopolecharges}
R[V_m] \;=\; \frac12\sum_{\rho}|\rho(m)|\,(1-R_\rho)\;-\;\frac12\sum_{\alpha}|\alpha(m)| ,
\qquad
\gamma[V_m] \;=\; -\frac12\sum_{\rho}|\rho(m)|\,\rho ,
\end{equation}
where $\rho$ runs over the weights of the chiral multiplets, with multiplicity, $R_\rho$ is the R-charge of the multiplet with weight $\rho$, and $\alpha$ runs over all roots. A flavour charge is given by
the second formula with the last $\rho$ replaced by the charge of the multiplet. One component of each $Q_i$ is charged under the flux, so the axial charge of
$V_\pm$ is $-\tfrac12\cdot4\cdot\tfrac12=-1$.

For $N=2$ the tensor has the single weight $-2e_1$ and there are no roots, so
\begin{equation*}
R[V_\pm]=2\big(1-\tfrac r2\big)+1=3-r ,\qquad \gamma[V_\pm]=-2e_1+2e_1=0 .
\end{equation*}

For $N\ge3$ we evaluate the formulas in the theory with gauge group $U(N-1)$ and a field in $X_N$, at the point of $X_N$ given by the algebra \eqref{eq:degenerate} with three membranes coincident and the others apart. This is a smooth point, so the
fluctuations of the field are linear. The unbroken gauge group is $U(2)$, up to permutations of the other membranes, and it contains the flux. The Higgs mechanism removes the other
gauge fields together with components of the field of the same charges, and their contributions to \eqref{eq:monopolecharges} cancel. What is left is the theory of three membranes, with
gauge group $U(2)$ and a tensor with the four weights \eqref{eq:cubicweights}.
On the flux $(1,0)$ these weights take the values $-2,-1,0,1$, the two roots take the values
$\pm1$, and the charged component of each $Q_i$ has weight $e_1$. So
\begin{gather}
\label{eq:Rsum}
R[V_\pm]\;=\;\tfrac12\cdot4\,\big(1-\tfrac r2\big)+\tfrac12\cdot4-\tfrac12\cdot2\;=\;3-r ,\\
\label{eq:qzero}
\gamma[V_\pm]\;=\;-2e_1-\tfrac12\big[\,2(-2e_1+e_2)+(-e_1)+(e_1-2e_2)\,\big]\;=\;0 .
\end{gather}
The flux breaks $U(N-1)$ to $U(1)\times U(N-2)$, and $V_\pm$ can only carry powers of the two determinants. Both powers are visible in the $U(2)$ above, so \eqref{eq:qzero} shows that $V_\pm$ are gauge invariant.

For $N=4,5$ the further factor $K_N$ of the gauge group is broken completely at this point, and its contributions cancel against those of components of $\varphi$ in the same way. That $V_\pm$ are neutral under the
second factor as well is shown in \cref{app:monopoles}.

\paragraph{The effect of the superpotential.}
Let $J$ and $A$ be the charges under $U(1)_J$ and $U(1)_A$. By \eqref{eq:charges} the term $\Vp$ alone preserves the combination $J+A$, and $\Vm$ alone preserves $J-A$. The two together break
both, and no abelian flavour symmetry is left, as expected for $\TN$ (\cref{sec:globalform}).

The R-symmetry can be mixed with $U(1)_A$, which changes $r$, and with $U(1)_J$, which shifts $R[\Vp]$ and $R[\Vm]$ by opposite amounts. The condition $R[\Vp]=R[\Vm]=2$ excludes the second mixing and fixes
\begin{equation}
\label{eq:Rconditions}
r=1 ,\qquad R[x_i]=\tfrac12 ,
\end{equation}
the R-charge of free coordinates. This R-symmetry is the superconformal one if no abelian symmetry appears by accident in the infrared, and none is expected if the supersymmetry is enhanced to $\cN=8$.

\paragraph{No other couplings.}
A Fayet--Iliopoulos parameter and Chern--Simons terms are incompatible with the superpotential. The first is a real mass for $U(1)_J$, which $W$ breaks, and the second would give $V_\pm$ gauge charge.

There is also no other superpotential term that preserves $\mathfrak{su}(4)$ and the R-symmetry. Since $\varphi$ has R-charge zero and the $Q_i$ have R-charge $\tfrac12$, a term built from the chiral multiplets must be of degree four in the $Q_i$. The only $\mathfrak{su}(4)$ singlet of this degree is the determinant of the four $Q_i$, up to a factor that depends on $\varphi$. It vanishes for
$N\le4$, where $\dim V\le3$. For $N=5$ it changes sign under odd permutations of the membranes, so only its square can appear, and this has R-charge four (\cref{app:discriminant}).

Other terms with monopole operators are excluded as well. The only bare monopole operators of non-zero flux with R-charge at most two are $V_\pm$ (\cref{app:monopoles}), and dressing with chiral multiplets cannot lower the R-charge.
Since $V_\pm$ already have R-charge two, they could be dressed only with $\varphi$. The dressing factor would have to be invariant under the scalar matrices \eqref{eq:centre}, which the flux leaves unbroken. But all components of $\varphi$ have the same non-zero charge under them, so no polynomial in $\varphi$ of positive degree is allowed.

\subsection{The moduli space of vacua}
\label{sec:moduli}

We now compare the vacua of the theories of \cref{tab:theories} with $M_N=\C^{4(N-1)}/S_N$, the space of relative positions of the membranes. The Higgs branch is $M_N$, and we argue that the superpotential lifts the Coulomb directions.

\paragraph{The vacuum equations.}
Let $\sigma$ be the real scalar of the vector multiplet, in the Lie algebra of $G_N$, and let $\mu$ be the moment map for the action of $G_N$ on the chiral multiplets. There is no Chern--Simons term and no Fayet--Iliopoulos parameter. The superpotential $W$ is not a polynomial in the chiral multiplets, and we consider its effect below. Without it the classical vacuum equations are
\begin{equation}
\label{eq:vacuum}
\mu(\varphi,Q)=0 ,\qquad \sigma\cdot\varphi=0 ,\qquad \sigma\cdot Q_i=0 ,
\end{equation}
up to gauge transformations. For $N=2$ they are
\begin{equation}
\label{eq:vacuumtwo}
\textstyle\sum_i|Q_i|^2=2|\varphi|^2 ,\qquad \sigma\varphi=0 ,\qquad \sigma Q_i=0 .
\end{equation}

\paragraph{The Higgs branch.}
The solutions with $\sigma=0$ form the space $M_N$,
\begin{equation}
\label{eq:higgs}
\{\mu=0\}/G_N \;=\; \big(\Phi_N\times V^{\oplus4}\big)\big/\!\!\big/G_{N,\C} \;=\; M_N .
\end{equation}
Where the membranes are apart, $\varphi$ is a general tensor. All general tensors are related by the complexified gauge group, and the subgroup that fixes one of them is $S_N$ (\cref{app:orbit}). The vacua with distinct positions therefore form an open subset of
\begin{equation}
\label{eq:generalvacua}
\big(G_{N,\C}/S_N\times V^{\oplus4}\big)\big/G_{N,\C} \;=\; V^{\oplus4}/S_N \;=\; \C^{4(N-1)}/S_N .
\end{equation}
Where membranes coincide the tensor in the vacuum is degenerate, and a continuous gauge group is unbroken. These vacua complete the moduli space, because the gauge-invariant polynomials in the chiral multiplets are
exactly the functions on $M_N$, generated by the traces $\operatorname{tr}Y_{i_1}\cdots Y_{i_k}$ of \eqref{eq:traces}. The argument is that of \cref{sec:modulispace}, applied to the tensor in place of the product.

We expect no quantum corrections to \eqref{eq:higgs}. A superpotential for the positions would be a holomorphic function of R-charge two
that is invariant under $\mathfrak{su}(4)$, and there is no such function (\cref{sec:monopoles}).

\paragraph{The Coulomb directions.}
Solutions with $\sigma\neq0$ exist only where a continuous gauge group is unbroken, that is, where membranes coincide. We first argue for $N=2$ that the superpotential lifts these vacua, and then turn to general $N$.

For $N=2$ the solutions with $\sigma\neq0$ have $\varphi=Q_i=0$ and form two half-lines, $\sigma>0$ and $\sigma<0$. Along them the charged
fields are massive and a free $U(1)$ vector multiplet remains, whose photon is dual to a periodic scalar $\vartheta$. Far from the origin the monopole operators are \cite{Aharony:1997bx}
\begin{equation}
\label{eq:coulomb}
\Vp\;\sim\;e^{\,\sigma/g^2+i\vartheta}\quad(\sigma>0),\qquad\quad \Vm\;\sim\;e^{-\sigma/g^2-i\vartheta}\quad(\sigma<0),
\end{equation}
with $g$ the gauge coupling and a suitable normalisation of $\sigma$. Since $V_\pm$ are gauge invariant, no Chern--Simons term is generated along the half-lines. Without a superpotential both directions are therefore flat, and give additional vacua. The dual photon $\vartheta$ is the Goldstone boson of $U(1)_J$, which is spontaneously broken along them, and $\sigma$ is its superpartner.

The superpotential breaks $U(1)_J$ explicitly. Far from the origin the chiral field with a flat metric is $\log V_\pm$, and the derivative of $W$ with respect to it is $V_\pm$. This gives a potential
\begin{equation}
\label{eq:lifting}
U\;\sim\;|V_\pm|^2\;\sim\;e^{\,2|\sigma|/g^2} ,
\end{equation}
which grows away from the origin. The vacua at $\sigma\neq0$ are lifted, and $\sigma$ is pushed back to zero, where the Higgs branch is.

Quantum corrections to $W$ do not change this. To see it, write $W={h_+\Vp+h_-\Vm}$ and let the constants $h_\pm$ carry charges such that $W$ is neutral under $U(1)_J$ and $U(1)_A$ and has R-charge two. On the half-line $\sigma>0$ the only light field is $\Vp$, and a correction would be a holomorphic function of $h_+$, $h_-$ and $\Vp$ with the same charges as $W$. By \eqref{eq:charges} the only such function is $h_+\Vp$, up to a constant factor, and it is already present. The same holds for $\Vm$ on the half-line $\sigma<0$.

For general $N$ the same argument applies where two membranes coincide and the others are apart, since the theory there is that of two membranes together with neutral fields (\cref{sec:coincident}), and $V_\pm$ are its monopole operators (\cref{sec:monopoles}). The neutral fields are at most three relative positions, each in the $\rep4$ of $\mathfrak{su}(4)$. They have no holomorphic invariant, so they cannot enter a correction to $W$.

Where more membranes coincide there are more Coulomb directions. Along each of them $\Vp$ or $\Vm$ grows, so the superpotential lifts these directions, as in $U(N_c)$ theories with this superpotential \cite{Benini:2017dud}. We have not excluded corrections to $W$ in these cases, or analysed the theory at $\sigma=0$, where the branches meet. A check is the number of massive vacua: with $W$ it is the number expected for $\TN$, and without $W$ it is larger (\cref{sec:vacua}).

\subsection{Theories of fewer membranes}
\label{sec:coincident}

Where membranes coincide, the gauge theory should reduce to the theories of the coincident membranes. We first show this for two of three membranes, and then give the unbroken gauge group and the massless fields for every $N\le5$.

\paragraph{Two of three membranes.}
For $N=3$ take the $Q_i$ along the first vector of a basis of $V$ of weights $e_1,e_2$, and the cubic form $\varphi$ with a double root, $\varphi=u_1^2u_2$ times a generator of $\det V$, where $u_1,u_2$ are the dual coordinates. By \eqref{eq:cubicweights} this component of $\varphi$ has weight $-e_1$, so $U(2)$ is broken to the $U(1)$ that acts with charge one on the second basis vector. The charges under this $U(1)$ are
\begin{equation}
\label{eq:twoofthree}
\varphi:\ \ 1,\,0,\,-1,\,-2 ,\qquad\quad \text{broken generators}:\ \ 1,\,0,\,-1 ,\qquad\quad Q_i:\ \ 0,\,1 .
\end{equation}
The Higgs mechanism removes the first three components of $\varphi$. What is left is a $U(1)$ gauge theory with four chiral multiplets of charge $1$ and one of charge $-2$, as for
$N=2$ in \cref{tab:theories}, and four neutral chiral multiplets, the position of the third membrane relative to the pair.

\paragraph{The general case.}
Let the $N\le5$ membranes form coincident sets of sizes $n_1,\dots,n_k$, at $k$ distinct positions. The gauge group is broken to
\begin{equation}
\label{eq:breaking}
G_N\ \longrightarrow\ \prod_{a=1}^k G_{n_a} ,\qquad\quad G_1=1 ,
\end{equation}
and the fields decompose as
\begin{equation}
\label{eq:fewer}
\Phi_N\,\ominus\,\Big(\mathfrak g_N\ominus\bigoplus_{a=1}^k\mathfrak g_{n_a}\Big) \;=\; \bigoplus_{a=1}^k\Phi_{n_a} ,\qquad\quad
V \;=\; \bigoplus_{a=1}^k V_a\ \oplus\ \C^{k-1} ,
\end{equation}
where $\mathfrak g_n$ is the Lie algebra of $G_n$, $\Phi_1=0$, and $V_a$ is the representation $V$ of $G_{n_a}$. The bracket contains the broken generators, which the Higgs mechanism removes from the tensor. Each set therefore has its own gauge group, tensor and four fields $Q_i$. The $4(k-1)$ neutral components of the $Q_i$ are
the relative positions of the sets.

To derive \eqref{eq:breaking}, we first find the algebra in the vacuum. The points of the Higgs branch are the closed orbits of the complexified gauge group. Every algebra with these positions degenerates to \eqref{eq:degenerate}, so this is the algebra in the vacuum. The symmetries that preserve its four elements form the group $\prod_aGL(V_a)$. By \eqref{eq:extension}, the complexified unbroken group is an extension of this group by the subgroup of $K_{N,\C}$ that fixes the tensor.

If at most three membranes coincide, this subgroup is trivial and all the symmetries lift to the tensor (\cref{app:orbit}), so \eqref{eq:breaking} follows. If all $N$ coincide, the tensor vanishes and $G_N$ is unbroken. The remaining case is four of five membranes, where the unbroken group is $G_4$ (\cref{app:orbit}).

We have checked \eqref{eq:fewer} in each case from the charges under the maximal torus. Where two membranes coincide and the others are apart, $V_\pm$ are the monopole operators of the unbroken $U(1)$ (\cref{sec:monopoles}). In the other cases we have not followed the superpotential through the Higgs mechanism.

\subsection{Symmetries and their global form}
\label{sec:globalform}

So far we have used only the Lie algebra $\mathfrak{su}(4)$ of the flavour symmetry. We first recall why $\cN=8$ supersymmetry leads to this algebra. We then find the global form that $\cN=8$ supersymmetry predicts, and show that the same group acts faithfully in the theories above.

\paragraph{The Lie algebra.}
The $\cN=8$ superconformal algebra has R-symmetry $\mathfrak{so}(8)$. The supercharges transform in the spinor representation $\rep8_s$, and the scalars of a free membrane in the vector representation $\rep8_v$.
An $\cN=2$ subalgebra contains two of the eight supercharges, and the part of $\mathfrak{so}(8)$ that preserves
this pair is
\begin{equation}
\label{eq:commutant}
\mathfrak{so}(2)\oplus\mathfrak{so}(6)\;\cong\;\mathfrak u(1)_R\oplus\mathfrak{su}(4) .
\end{equation}
The first summand is the R-symmetry of the $\cN=2$ subalgebra. The second commutes with the subalgebra, so it is
a flavour symmetry. The representations decompose as
\begin{equation}
\label{eq:branching}
\rep8_v\to\rep4_{1/2}+\overline{\rep4}_{-1/2},\qquad \rep8_s\to\rep1_{1}+\rep6_{0}+\rep1_{-1} ,
\end{equation}
and the positions of the membranes transform in the representation $\rep4$, with R-charge $\tfrac12$.

If $\TN$ has no continuous symmetry besides $\mathfrak{so}(8)$, its flavour symmetry as an $\cN=2$ theory is
therefore exactly $\mathfrak{su}(4)$. This is what the superpotential leaves in the theories above, with the same
R-charge (\cref{sec:monopoles}).

\paragraph{The global form.}
In an $\cN=8$ theory the group that acts faithfully on the operators is $\mathrm{Spin}(8)$ or a quotient of it by central elements. The supercharges transform in the $\rep8_s$, so the quotient can only be by the central element that leaves the $\rep8_s$ invariant. This element reverses the sign of the positions.
For $N\ge3$ the theory $\TN$ contains a half-BPS operator cubic in the positions \cite{Agmon:2019imm}, which changes sign, and the group is $\mathrm{Spin}(8)$.
For $N=2$ there is no such operator. Reversing the sign only exchanges the two membranes, so we expect it to act trivially. The group is then the quotient, which is the $SO(8)$ whose
vector representation is the $\rep8_s$.

The subgroup of $\mathrm{Spin}(8)$ that commutes with $U(1)_R$ is $(SU(4)\times U(1)_R)/\Z_2$. The generator $\omega=i\cdot1_4$ of the centre of $SU(4)$ acts as $i$ on the $\rep4$
and as $-1$ on the $\rep6$, so by \eqref{eq:branching} the $\Z_2$ is generated by $(\omega^2,e^{2\pi iR})$, and $\omega^2$ is the central element that leaves the $\rep8_s$ invariant. For $N=2$ we also divide by $\omega^2$, which reduces $SU(4)$ to $SO(6)$ and leaves only integer R-charges. The groups expected for
the $\cN=2$ theories are therefore
\begin{equation}
\label{eq:faithful}
\begin{aligned}
N=2:&\quad SO(6)\times U(1)_R ,\\
N\ge3:&\quad \big(SU(4)\times U(1)_R\big)/\Z_2 .
\end{aligned}
\end{equation}

These are the groups that act faithfully on the gauge-invariant operators of the theories above. To see this, let $(-1)^F$ be the rotation by $2\pi$.
Up to a gauge transformation,
\begin{equation}
\label{eq:centrerelation}
\omega \;=\; e^{\,i\pi R}\,(-1)^F
\end{equation}
on every field and on the monopole operators. For the latter it follows, for every flux, from the determinant conditions and the standard formulas for the charges and the spin.
The square of this relation is $\omega^2=e^{2\pi iR}$, which gives the quotient by $\Z_2$.

The supercharges and the operators quadratic in the $Q_i$ allow only one further quotient, by $\omega^2$ itself. This element multiplies an operator of degree $d$ in the $Q_i$ by
$(-1)^d$. For $N=2$ it is a gauge transformation, the gauge-invariant operators have even degree and integer
R-charge, and $SU(4)$ is reduced to $SO(6)$. For $N=3,4,5$ there are also the cubic invariants $\operatorname{tr}Y_iY_jY_k$ of \cref{sec:modulispace}, so
$\omega^2$ acts non-trivially and there is no further quotient.
\section{The superconformal index}
\label{sec:index}
The superconformal index of the theories of \cref{tab:theories} contains the chiral operators expected from the moduli space. For $N=2,3,4$ it also agrees, to the orders we have computed, with the index of the ABJM theory at level one and with that of the ADHM theory, once the free sector is divided out. We begin with the chiral operators, a check that does not refer to any other description of $\TN$, and then compare with the two theories. For $N=5$ we have not expanded the index formula, and at the end of the section we count operators instead.

\subsection{The index formula}
\label{sec:indexformula}
The index counts local operators, with signs, as a trace over the states of the theory on a two-sphere,
\begin{equation}
\label{eq:trace}
\cI_N=\operatorname{Tr}\,(-1)^{F}\,x^{R+2j_3}\,\prod_{i=1}^4y_i^{F_i} ,\qquad (-1)^F=e^{2\pi i j_3}.
\end{equation}
Here $j_3$ is a component of the spin, and only states whose energy is $R+j_3$ contribute. A chiral operator of R-charge $R$ and spin zero contributes $x^R$. The
fugacities $(y_1,\dots,y_4)$, with $y_1y_2y_3y_4=1$, form an element of the maximal torus of $SU(4)$. The charge $F_i$ is one on $Q_i$ and zero on the other three. There are no other fugacities, since the superpotential breaks the
topological and the axial symmetry.

For a gauge theory the index is a sum over the magnetic fluxes $m$ of the gauge group $G_N$ of an integral over its maximal torus \cite{Imamura:2011su,Kapustin:2011jm}. With $q=x^2$,
\begin{equation}
\label{eq:index}
\begin{aligned}
\cI_N=\frac1{|\mathcal W_N|}\sum_m(-1)^{\gamma[V_m](m)}\oint\prod_k\frac{dz_k}{2\pi i z_k}\;
&\prod_{\alpha>0}q^{-|\alpha(m)|/2}\big(1-q^{|\alpha(m)|/2}z^{\alpha}\big)\big(1-q^{|\alpha(m)|/2}z^{-\alpha}\big)\\
&\times\prod_\rho\Big(\frac{q^{1/2}}{u_\rho}\Big)^{|\rho(m)|/2}
\frac{\poch{q^{1+|\rho(m)|/2}/u_\rho}{q}}{\poch{q^{|\rho(m)|/2}u_\rho}{q}} .
\end{aligned}
\end{equation}
Here $z$ is an element of the maximal torus, $|\mathcal W_N|$ is the order of the Weyl group, $\alpha$ runs over the positive roots and $\rho$ over the weights of the chiral multiplets, with multiplicity, and
$\poch{a}{q}=\prod_{k\ge0}(1-aq^k)$. The fugacity $u_\rho$ of the component of weight $\rho$ is $z^\rho x^{1/2}y_i$ for the $Q_i$ and $z^\rho$ for the tensor, which we take to be neutral under the R-symmetry (\cref{sec:monopoles}).
The contour is a torus on which $|u_\rho|<1$ for every weight. The coefficients of the expansion in $x$ can be computed exactly, and we have done this for $N=2,3,4$.

The sign in \eqref{eq:index} is absent from \cite{Imamura:2011su,Kapustin:2011jm}. We include it because we take $(-1)^F$ to be the rotation by $2\pi$. In a background of flux $m$ the spin of a particle of
charge $\rho$ is shifted by $|\rho(m)|/2$, and a gauge-invariant state has particles of total charge $-\gamma[V_m]$, where $\gamma[V_m]$ is the charge \eqref{eq:monopolecharges} of the bare monopole operator \cite{Dimofte:2011py}. For $N=2$ the
sign is always $+1$. For $N=3$ it matters first at order $x^{19/2}$, where we have confirmed it with the ADHM theory at $y_i=1$. For $N=4$ it does not affect the orders considered here.

\paragraph{Global forms.}
The global form of the gauge group enters through the lattice of its fluxes, which the Lie algebra does not determine. For $N=2,3$ the fluxes of $G_N$ are vectors of integers, and for $N=4,5$ they are
the pairs $(m;n)$ described in \cref{sec:monopoles}, with half-integral $n$ included for $N=5$.

For the flavour symmetry we use characters of $SU(4)$. The group that acts faithfully together with $U(1)_R$ is the quotient \eqref{eq:faithful}, and this restricts the representations that can appear.
At order $x^p$, with $p=R+2j_3$, the relation \eqref{eq:centrerelation} says that the generator $\omega$ of the centre of $SU(4)$ acts as
\begin{equation}
\label{eq:centreindex}
\omega\;=\;e^{i\pi p} .
\end{equation}
At integer orders only representations of $SO(6)$ appear, and at half-integer orders only representations of $SU(4)$ that are not representations of $SO(6)$. For $N=2$, where the faithful group is $SO(6)\times U(1)_R$, there
are no half-integer orders. We do not turn on background fluxes for the flavour symmetry.

\subsection{The first chiral operators}
\label{sec:operators}
The chiral operators made of the $Q_i$ and the tensor should be the functions on the moduli space $M_N$ (\cref{sec:moduli}). These are
the polynomials in the relative positions of $N$ points of $\C^4$ that are invariant under $S_N$. A polynomial of degree $d$ has R-charge $d/2$. Up to degree four their representations and numbers are
\begin{equation}
\label{eq:invariants}
\renewcommand{\arraystretch}{1.4}
\begin{array}{c|l|l|l}
N & R=1 & R=\tfrac32 & R=2 \\ \hline
2 & \Sym^2\rep4\ (10) & \text{--} & \Sym^4\rep4\ (35) \\
3 & \Sym^2\rep4\ (10) & \Sym^3\rep4\ (20) & \Sym^4\rep4 + \rep{20}'\ (55) \\
4,5 & \Sym^2\rep4\ (10) & \Sym^3\rep4\ (20) & 2\,\Sym^4\rep4 + \rep{20}'\ (90)
\end{array}
\end{equation}
where $\rep{20}'$ is the representation with Young diagram $(2,2)$. The operators of R-charge $1$ are the sums over the points of quadratic monomials
in the coordinates, and those of R-charge $\tfrac32$ the sums of cubic monomials. In the gauge theories they are the polynomials (\cref{app:monopoles})
\begin{equation}
\label{eq:twenty}
\renewcommand{\arraystretch}{1.4}
\begin{array}{c|cccc}
N & 2 & 3 & 4 & 5\\\hline
R=1 & \varphi Q^2 & \varphi^2Q^2 & \varphi^4Q^2 & \varphi^{10}Q^2\\
R=\tfrac32 & \text{--} & \varphi^3Q^3 & \varphi^6Q^3 & \varphi^{15}Q^3
\end{array}
\end{equation}

\paragraph{Comparison with the index.}
For $N=2,3,4$ the expansion of \eqref{eq:index} begins
\begin{equation}
\label{eq:operators}
\cI_N=1+\chi_{\Sym^2\rep4}\,x+\chi_N^{(3)}\,x^{3/2}+\big(\chi_N^{(4)}-\chi_{\rep{15}}\big)\,x^2+\dots ,
\end{equation}
where $\chi_N^{(3)}$ and $\chi_N^{(4)}$ are the $SU(4)$ characters of the representations in the last two columns of \eqref{eq:invariants}, and $\chi_2^{(3)}=0$. We tested this at randomly chosen values of the $y_i$.

Below order $x^2$ only free fields and chiral operators can contribute \cite{Razamat:2016gzx}. There is no term $x^{1/2}$, and so no free chiral multiplet is left. The theories therefore have exactly
the expected chiral operators of R-charge $1$ and $\tfrac32$, in the expected representations.

At order $x^2$ the index counts the marginal chiral operators minus the conserved currents \cite{Razamat:2016gzx}. We find the expected operators of R-charge $2$ minus a $\rep{15}$, the currents of the flavour symmetry $\mathfrak{su}(4)$. The coefficient at $y_i=1$ is
\begin{equation}
\label{eq:xsquared}
35-15=20,\qquad 55-15=40,\qquad 90-15=75 \qquad (N=2,3,4) .
\end{equation}
This agrees with the symmetry found in \cref{sec:monopoles}, unless further currents cancel against marginal operators. It tests the Lie algebra of the flavour symmetry and not its global form. The six additional supersymmetry currents of an $\cN=8$ theory are in
multiplets that contribute from order $x^3$ onwards \cite{Beratto:2020qyk}, and are not seen here.

\paragraph{The role of the superpotential.}
The superpotential enters the index only through the fugacities and the R-charge that it allows. The index formula nevertheless shows how it can remove the two abelian symmetries. At order $x^2$ the sector of zero flux contributes $\chi_N^{(4)}-\chi_{\rep{15}}-2$, where the $-2$ is
the contribution of the topological and the axial current. The only other contributions at this order come from the fluxes of $\Vp$ and $\Vm$, and each
adds one. This is what one expects if the two monopole operators combine with the two currents, which are then no longer conserved.

\subsection{Comparison with the ABJM and ADHM theories}
\label{sec:adhm}
Since the centre of mass decouples, the index of the ABJM theory $U(N)_1\times U(N)_{-1}$ should be the product of $\cI_N$ and the index of the free sector, which is four free chiral multiplets,
\begin{equation}
\label{eq:adhmcomparison}
\cI^{\rm ABJM}_N \;=\; \cI_{\rm free}\;\cI_N ,\qquad \cI_{\rm free}=\prod_{i=1}^4\frac{\poch{x^{3/2}/y_i}{q}}{\poch{x^{1/2}y_i}{q}} .
\end{equation}
The expansion of $\cI^{\rm ABJM}_N$ with $y_i=1$ is published for $N\le4$ \cite{Gang:2011xp}. The expansions of our theories are
\begin{equation}
\label{eq:series}
\begin{aligned}
\cI_2&=1+10x+20x^2+20x^3+65x^4+10x^5+55x^6+190x^7-205x^8+\dots,\\
\cI_3&=1+10x+20x^{3/2}+40x^2+104x^{5/2}+160x^3+160x^{7/2}\\
&\qquad+370x^4+480x^{9/2}+526x^5+\dots,\\
\cI_4&=1+10x+20x^{3/2}+75x^2+164x^{5/2}+450x^3+780x^{7/2}\\
&\qquad+1595x^4+2500x^{9/2}+4230x^5+\dots .
\end{aligned}
\end{equation}
We multiplied them by $\cI_{\rm free}$ at $y_i=1$ and compared with \cite{Gang:2011xp}, whose series end at the orders shown. For $N=2$ and $N=4$ every coefficient agrees.

For $N=3$ every coefficient agrees except one: the printed coefficient of $x^4$ in $\cI^{\rm ABJM}_3$ is $5734$, and \eqref{eq:series} requires $5743$. We believe that
the printed number is in error: our own expansions of the index of the $U(3)_1\times U(3)_{-1}$ theory and of the $U(3)$ ADHM theory both give $5743$. The error also enters the quotient by the free sector in the same reference.

\paragraph{All fugacities.}
The published series are at $y_i=1$. With all fugacities we have compared with the index of the ABJM theory \cite{Kim:2009wb} and with that of the ADHM theory \cite{Hayashi:2022ldo}, both of which we have expanded ourselves. The product $\cI_N\,\cI_{\rm free}$ agrees with
\begin{itemize}[itemsep=4pt,topsep=6pt,parsep=0pt,leftmargin=2em]
\item the index of the ABJM theory, through order $x^5$ for $N=2$ and $x^3$ for $N=3$;
\item the index of the ADHM theory, through order $x^6$ for $N=2$, $x^5$ for $N=3$ and $x^3$ for $N=4$.
\end{itemize}
This was tested at one randomly chosen value of the fugacities, modulo a large prime.

\subsection{Five membranes}
\label{sec:five}
For $N=5$ the integral in \eqref{eq:index} has dimension eight, and we have not expanded it. Instead we count the operators in each flux sector, with an assumption for the last two orders that we explain below. The result is
\begin{equation}
\label{eq:indexfivemore}
\cI_5=1+10x+20x^{3/2}+75x^2+220x^{5/2}+576x^3+\dots .
\end{equation}
We have also expanded the index of the ADHM theory for $N=5$. Divided by $\cI_{\rm free}$, it agrees with \eqref{eq:indexfivemore} at every order shown for $y_i=1$, and with all fugacities through order $x^2$. The orders $x^{5/2}$ and $x^3$ distinguish five membranes from four, for which the coefficients are $164$ and $450$.

Through order $x^2$ the count needs no assumption. Below order $x^4$ only the fluxes zero and those of $\Vp$ and $\Vm$ contribute (\cref{app:monopoles}). The sector of zero flux contains the polynomials counted in \eqref{eq:invariants}. At order $x^2$ it also contains the products of a $Q_i$ with
a fermion of the $Q_j$, which contribute $-\chi_{\rep{15}}-1$, and the product of the tensor with its fermion, which contributes $-1$. The fluxes of $\Vp$ and $\Vm$ add one each. They are allowed only because of the quotient by $\Z_2$ in $G_5$. Without it the coefficient of $x^2$ would be $73$ and not $75$.

The orders $x^{5/2}$ and $x^3$ rest on a counting rule that we assume and have not derived. Where the points are apart, an operator of zero flux is an $S_N$-invariant expression in the relative positions, their fermions and derivatives. The rule is that this expression, written in terms of the $Q_i$, the tensor and their
fermions, has to be regular where two points meet. Three further operators appear only where two points meet: $\Vp$, $\Vm$, and the product of the tensor with its fermion, which contributes with a minus sign. Each of them can be multiplied by a polynomial in the positions that remain. We assume that nothing further arises where more points
meet. For $N=3$ and $N=4$ the rule reproduces \eqref{eq:series} through order $x^3$. The agreement for $N=5$ tests the
rule together with the proposal, and is weaker evidence than the expansions for $N\le4$.

The comparisons of this section test the gauge group with its fluxes, the matter, and the symmetries and R-charges that the superpotential leaves. The role of the superpotential in removing vacua is discussed in \cref{sec:moduli} and tested in \cref{sec:vacua}.
\section{Massive vacua}
\label{sec:vacua}
With generic masses for its $\mathfrak{su}(4)$ flavour symmetry, the theory $\TN$ should have $p(N)$ massive vacua, one for each partition of $N$. This is a
further check of the proposal, and the superpotential $W=\Vp+\Vm$ is essential for it. With $W$ we find $2$, $3$ and $5$ vacua for $N=2,3,4$, and
a numerical search finds $7$ for $N=5$. These are the numbers $p(N)$. Without $W$ the gauge theory has two more abelian symmetries, and with generic masses for all its symmetries it has more vacua.

\subsection{The expected number of vacua}
\label{sec:expectedvacua}
The expected number of vacua is $p(N)$. This is the number for the full theory of $N$ membranes, with the centre of mass. The free sector has one vacuum when its four chiral multiplets are massive, so the number for $\TN$ is the same.

One piece of evidence comes from the mass deformation that preserves sixteen supercharges. The dual geometries predict $p(N)$ vacua \cite{Lin:2004nb,Gomis:2008vc}, and $p(N)$ is the Witten index of the ABJM theory with this deformation \cite{Kim:2010mr}. For a suitable $\cN=2$ subalgebra it is a particular real mass in
$\mathfrak{su}(4)$. The Witten index is the same for generic masses, because on a circle the masses become complex and the special values at which a vacuum can go to infinity can be avoided \cite{Intriligator:2013lca}.

The number has also been found by solving the vacuum equations. Those of the ADHM theory have $p(N)$ solutions, one for each partition of $N$, computed numerically for $N\le21$ \cite{Peng:2026udd}. Those of the ABJM theory have been solved at special masses for $N\le5$, again with $p(N)$ solutions \cite{Faedo:2026hbo}.

\subsection{The vacuum equations}
\label{sec:vacuumequations}
To count the vacua we put the theory on $\mathbb{R}^2\times S^1$. With generic masses the vacua are isolated, and are the critical points of the effective twisted
superpotential \cite{Closset:2017zgf}. The masses and the holonomies around the circle combine into complex fugacities. The number of vacua found in this way is the Witten index: a vacuum in flat space with a topological sector or a discrete
gauge group is counted with its number of states on a torus \cite{Intriligator:2013lca}.

\paragraph{The parameters.}
Let $w_1,\dots,w_4$ be the fugacities of the four $Q_i$. They are the $y_i$ of \cref{sec:index} without the condition that their product is one, because we also count vacua without the superpotential. The flavour symmetry algebra is then
$\mathfrak{su}(4)\oplus\mathfrak{u}(1)_J\oplus\mathfrak{u}(1)_A$ (\cref{sec:monopoles}), and there are two more parameters: the product
$\prod_iw_i$, and a fugacity $\zeta$ for the topological symmetry. We define $\zeta$ to be the fugacity of $U(1)_J$ times $(\prod_iw_i)^{-1/2}$. Then
$\Vp$ has fugacity $\zeta$ and $\Vm$ has fugacity $(\zeta\prod_iw_i)^{-1}$. A term of the superpotential must be neutral, so $\Vp$ and $\Vm$ respectively require
\begin{equation}
\label{eq:walls}
\zeta=1\qquad\text{and}\qquad \zeta\,\textstyle\prod_i w_i=1 .
\end{equation}
This is the only way in which the superpotential enters the vacuum equations. With both terms $\zeta=1$ and $\prod_iw_i=1$, so that
$(w_1,\dots,w_4)$ is an element of the complexified maximal torus of $SU(4)$.

\paragraph{The equations.}
The vacua are solutions, on the complexified maximal torus of the gauge group and up to the Weyl group, of
\begin{equation}
\label{eq:vacuumequations}
\prod_{\rho}\Big(\frac{1-u_\rho}{u_\rho^{1/2}}\Big)^{\rho(m)}\;=\;(-1)^{\sum_{\alpha>0}\alpha(m)}\,
\big(\zeta\,\textstyle(\prod_iw_i)^{1/2}\big)^{-t(m)}
\qquad\text{for every magnetic flux } m .
\end{equation}
Here $\rho$ runs over the weights of the chiral multiplets, $u_\rho$ is the fugacity of the component of weight
$\rho$, $\alpha$ runs over the positive roots, and $t(m)=\sum_am_a$ is the topological charge, the sum of the entries of the $U(N-1)$ flux, so that $t(m_+)=1$. It
is enough to impose this on a basis of the fluxes. The half powers on the two sides combine to
single-valued functions on the torus.

When denominators are cleared, the equations acquire solutions with $u_\rho=1$ for some $\rho$, which are not vacua. We leave them out, and also the solutions fixed by an element of the Weyl group, where the gauge group is not broken
to its torus. The latter are believed not to correspond to vacua \cite{Closset:2017zgf}.

\paragraph{The global form of the gauge group.}
The count does not depend on the global form of the flavour symmetry, since the real masses are elements of $\mathfrak{su}(4)$. It does depend on that of the gauge group: the torus and the fluxes in
\eqref{eq:vacuumequations} are those of the group $G_N$ of \cref{tab:theories}.

For $N=5$ the quotient by $\Z_2$ has two effects. First, the solutions $(g,h)$ and $(g,-h)$ are the same vacuum. They are never related by the Weyl group, because the five eigenvalues of $h$ are distinct and
not zero, so the quotient halves the number of solutions. Second, there are half-integral fluxes, among them $m_+$, and \eqref{eq:vacuumequations} must hold for them as well. Without the quotient only the square of the equation for $m_+$ would be
imposed, and $\Vp$ and $\Vm$ would not exist.

For $N=5$ the equation for the half-integral flux $m_+$ has the sign $-1$ on the right, which the equations for the integral fluxes do not determine. To change this sign is to replace $\zeta$ by $-\zeta$. With the sign that follows from the roots, vacua go to infinity at
the values of $\zeta$ where $\Vp$ and $\Vm$ are neutral, as they should (\cref{sec:vacuatwo}).

\subsection{Two membranes}
\label{sec:vacuatwo}
For $N=2$ there is one unknown $s$, with $u=w_is$ for the $Q_i$ and $u=s^{-2}$ for $\varphi$. Equation
\eqref{eq:vacuumequations} becomes
\begin{equation}
\label{eq:vacuatwo}
\zeta\,\textstyle\prod_{i=1}^4(1-w_is)\;=\;(1-s^2)^2 .
\end{equation}
For generic parameters it has four solutions. The coefficient of $s^4$ is $\zeta\prod_iw_i-1$ and the constant term is $\zeta-1$. On the
first locus of \eqref{eq:walls} one solution goes to $s=0$, and on the second locus one goes to $s=\infty$. With both terms of $W$ the equation reduces to
\begin{equation}
\label{eq:vacuatwoW}
e_3\,s^2-(e_2+2)\,s+e_1\;=\;0 ,
\end{equation}
where $e_k$ is the elementary symmetric function of degree $k$ in the $w_i$. Two solutions remain, and $p(2)=2$. At the mass of \cref{sec:expectedvacua} that preserves sixteen
supercharges, $w=(a,a,a^{-1},a^{-1})$, they are $s=\tfrac c2$ and $s=\tfrac2c$ with $c=a+a^{-1}$, so both are present there as well.

We read this as follows. When the mass of $\Vp$ or $\Vm$ is taken to zero, one vacuum goes to infinity along the Coulomb branch, in the direction of that operator. The corresponding term
of $W$ forbids this mass, and lifts the direction.

\subsection{The number of vacua for $N\le5$}
\label{sec:counts}
For $N=3,4,5$ vacua again go to infinity on each locus, now more than one. The numbers of vacua are
\begin{equation}
\label{eq:vacuacounts}
\renewcommand{\arraystretch}{1.2}
\begin{array}{l|cccc}
N & 2 & 3 & 4 & 5\\\hline
\text{no superpotential} & 4 & 10 & 31 & 80\\
W=\Vp\ \text{or}\ W=\Vm & 3 & 6 & 14 & 27\\
W=\Vp+\Vm & 2 & 3 & 5 & 7\\\hline
p(N) & 2 & 3 & 5 & 7
\end{array}
\end{equation}
For $N=2,3,4$ the solutions are counted algebraically, in exact arithmetic modulo one prime and at one random
point of the parameters. For $N=5$ they come from a numerical search, described below. It need not find every solution, so these numbers are lower bounds.

\paragraph{The role of the superpotential.}
Both terms of $W$ are needed to reach $p(N)$.

The additional vacua of the theory without $W$ appear when masses are given to its two additional symmetries. As these masses are taken to zero the vacua go to infinity along the Coulomb branch, and the directions of $\Vp$ and $\Vm$ become part of the moduli space.
The remaining $p(N)$ solutions are then not all the vacua, and the Witten index is not defined. The superpotential lifts these directions, by the argument of \cref{sec:moduli}, and leaves the $p(N)$ vacua.

\paragraph{Five membranes.}
For $N=5$ there are eight equations in eight unknowns. The search follows known solutions around closed paths in the space of parameters, and adds any new solutions that
come back. Two independent searches stop at the same $80$ solutions for generic parameters. Of these, $27$ survive on each of the two loci of \eqref{eq:walls} and $7$ on both, while the
others leave the torus. For $N=2,3,4$ the same search, run without knowledge of the answer, gives exactly the counts of \eqref{eq:vacuacounts}.

\subsection{The vacua and the symmetric group}
\label{sec:vacuaSN}
For $N\le5$ and small masses, the $p(N)$ vacua correspond one to one to the irreducible representations of $S_N$, the group that a general tensor leaves unbroken (\cref{sec:moduli}). This explains the number: there is one such representation for each partition of $N$.

Write $w_i=e^{\mu_i}$, where the masses $\mu_i$ are small in units of the inverse radius of the circle and $\sum_i\mu_i=0$. Let $e^{\sigma_1},\dots,e^{\sigma_{N-1}}$ be the fugacities of the components of $V$. In the vacuum that corresponds to the representation $R$, to leading order in the masses,
\begin{equation}
\label{eq:vacuaSN}
\sum_{a=1}^{N-1}\sigma_a \;=\; \tfrac12\,\sqrt{\mu_1\mu_2\mu_3\mu_4}\;\,c(R) ,\qquad\quad c(R)=\sum_{(i,j)\in R}(j-i) .
\end{equation}
The sum in $c(R)$ runs over the boxes of the Young diagram of $R$, in row $i$ and column $j$. It is the value in $R$ of the sum of all transpositions, and for $N\le5$ it is different for each $R$. The other sign of the square root exchanges $R$ with its product with the sign representation.

For $N=2$, equation \eqref{eq:vacuatwo} at small masses becomes $4\sigma^2=\mu_1\mu_2\mu_3\mu_4$. Its two solutions are the trivial and the sign representation of $S_2$, with $c(R)=\pm1$.

\paragraph{The two-dimensional theory.}
In these vacua the $\sigma_a$ are quadratic in the masses. The $Q_i$ are then much heavier than the tensor, and enter only through the product of their masses. With both terms of $W$, equation \eqref{eq:vacuumequations} becomes
\begin{equation}
\label{eq:lightvacua}
\prod_{\rho}\big(-\rho(\sigma)\big)^{\rho(m)}\;=\;(-1)^{\sum_{\alpha>0}\alpha(m)}\,\big(\mu_1\mu_2\mu_3\mu_4\big)^{-t(m)} ,
\end{equation}
where $\rho$ now runs over the weights of $\varphi$ only. These are the vacuum equations of a two-dimensional theory with gauge group $G_N$ and the single field $\varphi$. The heavy $Q_i$ leave behind an effective Fayet--Iliopoulos parameter, set by the product of their masses. It forces $\varphi$ to be a general tensor, which breaks $G_N$ to $S_N$ and leaves no massless field.

\paragraph{The representations.}
What remains is a two-dimensional gauge theory with group $S_N$, which has one vacuum for each irreducible representation $R$ \cite{Benizri:2024mpx}. In this theory the operator $2\sum_a\sigma_a$ becomes $\sqrt{\mu_1\mu_2\mu_3\mu_4}$ times the sum of all transpositions. In the vacuum $R$ this sum takes the value $c(R)$, which reproduces \eqref{eq:vacuaSN}.

The transpositions come from the discriminant $\Delta(\varphi)$ of \cref{app:discriminant}, which vanishes exactly where $\varphi$ is not a general tensor. Around a simple zero of $\Delta(\varphi)$ the $S_N$ holonomy is a transposition. An insertion of $2\sum_a\sigma_a$ at a point creates such a zero, because $\Delta$ is multiplied by the inverse square of the determinant of $V$. The $Q_i$ contribute a factor $\sqrt{\mu_1\mu_2\mu_3\mu_4}$ for each zero, where the choice of root absorbs a sign.

We have confirmed \eqref{eq:vacuaSN} directly from \eqref{eq:lightvacua}, exactly for $N=2,3,4$ and numerically for $N=5$. The numerical search finds seven solutions, and when the masses are increased they become the seven vacua of \eqref{eq:vacuacounts}.
\section{Discussion}
\label{sec:discussion}
We have proposed that the interacting sector $\TN$ of $N$ M2-branes is the infrared limit of a sigma model into a smooth moduli stack of commutative algebras, and have realised this sigma model for $N\le5$ as an $\cN=2$ gauge theory with $\mathfrak{su}(4)$ manifest. As far as we have tested the gauge theories, their moduli space,
superconformal index and massive vacua are those expected of $\TN$. It would be good to derive the gauge theories from the ADHM theory by a sequence of known dualities, and to
understand the superpotential from the geometry of the membranes.

The main open question is which smooth stack describes $N\ge6$ membranes. Large parts of the construction are the same for every $N$: the gauge group factor $U(N-1)$, four fundamental chiral
multiplets $Q_i$, a field with values in the cone $X_N$, and the superpotential $W=\Vp+\Vm$ (\cref{sec:general,sec:monopoles}). What is missing is the stack $\mathcal X_N$ of \eqref{eq:stack}, which specifies the unbroken gauge symmetry and the massless fields at the singular points of $X_N$.

Smoothness alone does not determine this stack. The singularities of $X_N$ can be resolved for every $N$, compatibly with the action of $GL(V)$ \cite{Kollar}, and the resolved space in place of
$X_N$ gives a smooth target. This need not be the target that describes the membranes. For $N=4$, blowing up the apex of $X_4$ gives a target without the unbroken $SU(2)$ and the six massless doublets of our gauge theory.

For $N=4,5$ the stack $\mathcal X_N$ is the quotient of a vector space of tensors by a single group. We know of no such description for $N\ge6$ (\cref{app:whyfive}), and we expect that the stack is then not a global quotient, that is, not a space of matter fields divided by a single gauge group. The sigma model would not be a conventional gauge theory. It could still be described by a gauge theory near each point of the stack, with different gauge groups at different points.

For six membranes, the theories with fewer membranes already provide some of these local descriptions. Where the algebra is a direct product of smaller algebras, $X_6$ is locally the product of the cones
for its factors and a smooth space, and the theories for $N\le5$ apply. The new case is that of the singular points where the algebra is not a direct product and all six membranes coincide.
\section*{Acknowledgements}
The work of M.B. is funded by the European Union (ERC, SYMSPEC, 101171750).

\appendix
\section{Commutative algebras}
\label{app:algebras}

For $N\le5$ the product of a commutative algebra of rank $N$ can be written in terms of one tensor on which there is no
condition. This appendix describes the tensor for each $N$, the group that acts on it, and what changes after five.

The parametrisations are due to Delone and Faddeev \cite{DeloneFaddeev} for $N=3$ and to
Bhargava \cite{BhargavaIII,BhargavaIV} for $N=4$ and $5$, over the integers. We follow \cite{BST} for $N=3$,
\cite{WoodQuartic} for $N=4$ and \cite{ODorney,BhargavaQuintic,LVW} for $N=5$, and work over $\C$. We have also checked the
identities below by computer, symbolically for $N\le4$ and at rational values of the tensor for $N=5$.

We use the notation of \cref{sec:positions}: $A=\C\oplus V$, with $V$ the elements of trace zero, and
$u\cdot v=\beta(u,v)+m(u,v)$ for $u,v\in V$. The trace form is $\operatorname{tr}(uv)=N\beta(u,v)$. For the algebra $\C^N$ of functions on $N$
points let $\varepsilon_\alpha\in V$ be the trace-zero part of the function that is one at the point $\alpha$ and zero at the others.

\subsection{The tensors}
\label{app:tensors}
A product on $\C\oplus V$ with unit is a pair $(\beta,m)$ subject to associativity, a set of quadratic
equations. For $N\le5$ the equations are solved: $\beta$ and $m$ are polynomials in a smaller tensor on which there is no condition, as follows.
\begin{equation}
\label{eq:parametrisations}
\setlength{\arraycolsep}{4pt}
\renewcommand{\arraystretch}{1.35}
\begin{array}{c|l|l|l|c|c}
N & \text{tensor} & \text{geometry} & \text{group} & \deg m & \deg\beta \\ \hline
2 & \varphi\in \Sym^2V^* & w^2=\varphi & GL(V) & \text{--} & 1 \\
3 & \varphi\in\Sym^3V^*\otimes\det V & \text{3 points on a line} & GL(V) & 1 & 2 \\
4 & \varphi\in\Sym^2V^*\otimes M & \text{4 points in a plane} & \det g=\det h & 2 & 4 \\
5 & \varphi\in V^*\otimes\Lambda^2M & \text{5 points in } \PP^3 & \det g=(\det h)^2,\ \text{mod }\Z_2 & 5 & 10
\end{array}
\end{equation}
The last two columns give the degrees of $m$ and $\beta$ in the tensor; for $N=2$ the product $m$ vanishes. The space $M$ has dimension two for
$N=4$ and five for $N=5$, and $(g,h)\in GL(V)\times GL(M)$. The group of the fourth
column is $G_{N,\C}$, the complexification of the gauge group $G_N$ of \cref{tab:theories}, where $\Z_2$ is generated by $(1,-1)$. The product is
defined and associative for every value of the tensor \cite{BST,WoodQuartic,ODorney}. Conversely, every commutative algebra of
rank $N\le5$ comes from a tensor \cite[Theorem 3.1]{BSW}. The explicit products are given in \cref{app:three,app:four,app:five}.

For $N\ge3$ the picture is the same in each case. The $\varepsilon_\alpha$ are $N$ points of the projective
space of $V$, of dimension $N-2$. Three points on a line are the roots of one cubic. Four points in a plane are
the common points of two conics. Five points in $\PP^3$ are cut out by five quadrics, the Pfaffians of size four
of a $5\times5$ alternating matrix of linear forms. The tensor is the cubic, the pair of conics or the matrix, respectively.

\subsection{$N=2$ and $N=3$}
\label{app:three}
For $N=2$ the space $V$ has a basis $w$ with $w^2=\varphi$. For $N=3$ and
$v\in V$ put
\begin{equation}
\label{eq:cubic}
\varphi(v) \;=\; 1\wedge v\wedge v^2\ \in\ \Lambda^3A=\det V .
\end{equation}
This does not change when a constant is added to $v$, and it is a cubic form on $V$ with values in $\det V$.
Conversely, $m$ is the unique solution of $v\wedge m(v,v)=\varphi(v)$ with $\operatorname{tr}_Vm(v,\,\cdot\,)=0$, and $\beta$ is then fixed
by associativity. Explicitly, let $\eta,\theta\in A$ be elements whose trace-zero parts are a basis of $V$, with dual coordinates $(u_1,u_2)$, and
write $\varphi=(a u_1^3+b u_1^2u_2+c u_1u_2^2+d u_2^3)\,\eta\wedge\theta$. With constants added to $\eta$ and $\theta$ so that $\eta\theta$ is a
constant,
\begin{equation}
\label{eq:cubictable}
\eta\theta=-ad ,\qquad \eta^2=-ac-b\,\eta+a\,\theta ,\qquad \theta^2=-bd-d\,\eta+c\,\theta .
\end{equation}
This is associative for every $a,b,c,d$ \cite{BST}. The elements of trace zero are $\eta+\tfrac b3$ and
$\theta-\tfrac c3$. For $A=\C^3$ the cubic is
the product of the differences $\ell_1-\ell_2$, $\ell_1-\ell_3$, $\ell_2-\ell_3$ of the forms in \eqref{eq:positions}, up to a constant.

\subsection{$N=4$}
\label{app:four}
Write $\varphi(x)\in M$ for the value of the pair of quadratic forms at $x\in V$. The product is the unique solution
of
\begin{equation}
\label{eq:quarticidentity}
x\wedge y\wedge m(x,y)\;=\;\varphi(x)\wedge \varphi(y)\quad\text{for all } x,y\in V,\qquad \operatorname{tr}_V m(x,\,\cdot\,)=0 ,
\end{equation}
with $\beta$ fixed by associativity. The identity needs an identification of $\det V$ with $\det M$, and
$G_{4,\C}$ is the group that preserves it. For $A=\C^4$, with $(a_1,\dots,a_4)$ a function on the four points,
$M$ is $\C^3/\C\cdot(1,1,1)$ and
\begin{equation}
\varphi(a)\;=\;(a_1a_2+a_3a_4,\ a_1a_3+a_2a_4,\ a_1a_4+a_2a_3)\ \bmod (1,1,1) ,
\end{equation}
the resolvent map \cite{WoodQuartic}.

\subsection{$N=5$}
\label{app:five}
Write $\varphi(x)$ for the alternating $5\times5$ matrix at $x\in V$ and $\pi(x)\in M^*\otimes\det M$ for the
vector of its five signed Pfaffians of size four, quadratic in $x$. The product is the unique solution of
\begin{equation}
\label{eq:quinticidentity}
\pi(y)^{T}\varphi(x)\,\pi(z)\;=\;x\wedge y\wedge z\wedge m(y,z)\quad\text{for all } x,y,z\in V,\qquad
\operatorname{tr}_V m(y,\,\cdot\,)=0 ,
\end{equation}
with $\beta$ fixed by associativity; $m$ has degree $5$ and $\beta$ degree $10$ in $\varphi$. The identity needs
an identification of $\det V$ with $(\det M)^2$, and the group that preserves it is that of
\eqref{eq:parametrisations} before the quotient.
The identity is that of \cite[Definition 2.1]{ODorney}, in a different normalisation of $\varphi$.
For a tensor whose algebra is $\C^5$ the five Pfaffians vanish on the five lines of the $\varepsilon_\alpha$
\cite{BhargavaQuintic,LVW}.

For $N=4$ and $5$ the tensor contains more than the product, and where the points are not distinct different tensors can give the same algebra. For $N=4$, for example, the product is zero whenever
the two quadratic forms are proportional.

\subsection{Determinant conditions}
\label{app:characters}
For $(g,h)\in GL(V)\times GL(M)$ let $m'$, $\beta'$ be the product of the transformed tensor. Then
\begin{equation}
m'(gx,gy)\;=\;\chi\; g\,m(x,y),\qquad \beta'(gx,gy)\;=\;\chi^2\,\beta(x,y) ,
\end{equation}
where $\chi=1$ for $N=2,3$ and
\begin{equation}
\label{eq:character}
\chi \;=\; \frac{\det h}{\det g}\quad (N=4), \qquad\qquad \chi \;=\; \frac{(\det h)^2}{\det g}\quad (N=5) ,
\end{equation}
as one sees by transforming both sides of \eqref{eq:quarticidentity} and \eqref{eq:quinticidentity}. So $(g,h)$ acts on the product
as the change of basis $g$ exactly when $\chi=1$, that is, when the determinant conditions of \cref{tab:theories} hold. For $N=5$ we also
divide by $(1,-1)$, which acts trivially on all fields, and obtain $G_{N,\C}$.

For $N=3$ the factor $\det V$ plays the part of the determinant conditions. Without it $m$ transforms with $(\det g)^{-1}$, and
no gauge-invariant polynomial quadratic in the $Q_i$ exists. The traces \eqref{eq:traces} of degree $k$ in the $Q_i$ are multiplied by $\chi^k$, and are invariant under $G_{N,\C}$.

\subsection{Stabilisers}
\label{app:orbit}
The group $G_{N,\C}$ has an open orbit on the space of tensors, the orbit of the algebra $\C^N$, and the
subgroup that fixes a tensor on it is $S_N$ \cite{BSW}, acting on $V$ as on $\C^N/\C\cdot(1,\dots,1)$. For
$N=2$ this is immediate. For $N=3$ take $\varphi$ to be a cubic with three distinct roots
on the projective line of $V$. The elements of $GL(V)$ that permute the roots form, modulo scalars, the group
$S_3$, and each of them maps $\varphi$ to a multiple of itself. A scalar $\lambda$ acts on
$\varphi\in\Sym^3V^*\otimes\det V$ by $\lambda^{-3}\lambda^{2}=\lambda^{-1}$, so each has exactly one lift that fixes
$\varphi$, and the stabiliser is $S_3$.

For $N=4,5$ let $(g,h)$ fix the tensor of $\C^N$. It preserves the product, so $g$ is a permutation of the points. If $g=1$,
then for $N=4$ the matrix $h$ fixes the values $\varphi(x)$, which span $M$, and $h=1$. For $N=5$ it fixes, up to a common factor, the
vectors $\pi(x)$, which span $M^*$ because five points in $\PP^3$ in general position lie on five independent quadrics. Then $h$ is a scalar that
fixes $\varphi$, and $h=\pm1$, which is trivial in $G_{5,\C}$. Conversely, every permutation lifts to an element that fixes the
tensor \cite[Theorem 3.2]{BSW}.

For $N=5$ an odd permutation has $\det g=-1$, so $\det h=\pm i$. If it is a transposition then $h^2=\pm1$, and since
$(\det h)^2=-1$ the square of $(g,h)$ is $(1_4,-1_5)$. The stabiliser is therefore $S_5$ only after the quotient by $\Z_2$ (\cref{sec:content}).

\paragraph{Coincident points.}
For $N=4,5$ let the points form coincident sets of at most three. For each choice of sizes we have found a tensor $\varphi$ whose algebra is \eqref{eq:degenerate}, and for which the values $\varphi(x)$ span $M$
($N=4$) or the vectors $\pi(x)$ span $M^*$ ($N=5$). For $N=5$ and the sizes $3$ and $2$, for example, one such tensor is
\begin{equation}
\label{eq:threetwo}
\varphi(x)\;=\;x_1\,f_1\wedge f_2+x_2\,f_1\wedge f_4+x_3\,f_3\wedge f_5+x_4\,(f_2\wedge f_5+f_3\wedge f_4) ,
\end{equation}
where $f_1,\dots,f_5$ is a basis of $M$, and the components of $\pi(x)$ are $x_1x_3,\,x_1x_4,\,x_2x_3,\,x_2x_4,\,x_4^2$ up to sign.

As above, only the identity in $K_{N,\C}$ fixes such a tensor. The determinant formed by two vectors $\varphi(x)$, or by five vectors $\pi(x)$, is invariant under $K_{N,\C}$, so the vectors still span for every tensor in the closure of the orbit.
All orbits in the closure then have the same dimension, and the orbit is closed.

Near \eqref{eq:degenerate} every algebra is a product of algebras of rank at most three. The space of products is therefore smooth there, and the product determines all invariants of $K_{N,\C}$. For given values of the invariants there is only one closed orbit. So $\varphi$ is the tensor in the vacuum, up to gauge
transformations, and every symmetry of the algebra lifts to a unique element of $G_{N,\C}$ that fixes it.

For $N=5$ with four coincident points, write $M=U_3\oplus U_2$ with $\dim U_n=n$. Take the tensor that identifies the $V$ of the four points with $\Lambda^2U_3$, and whose remaining component is a non-zero element of $\Lambda^2U_2$. Its algebra is \eqref{eq:degenerate}. With a
suitable normalisation it solves the D-term equations of $SU(5)$, so its orbit is closed and it is the tensor in the vacuum. It is
fixed by the pairs $(h_3,h_2)$ in $GL(U_3)\times SL(U_2)$, up to a common sign. The map $(h_3,h_2)\mapsto(\Lambda^2h_3,\,(\det h_3)\,h_2)$ identifies this group with $G_{4,\C}$.

\subsection{The space $X_N$}
\label{app:quotient}
We now show that $\Phi_N/\!\!/K_{N,\C}$ is the space of products $X_N$ of \eqref{eq:XN} for $N=4,5$, with $K_{4,\C}=SL(2,\C)$ and $K_{5,\C}=SL(5,\C)$. The
components of $\beta$ and $m$ are invariant under $K_{N,\C}$, so they define a map from $\Phi_N/\!\!/K_{N,\C}$ to the closure in
\eqref{eq:XN}. By \cref{app:orbit} two tensors with the same product, that of $N$ distinct points, are related by $K_{N,\C}$, so the map is
one-to-one at a general point. The quotient is normal. It is therefore the normalisation $X_N$ if the map is finite, which is the case if
every tensor with $m=0$ can be contracted to zero by a one-parameter subgroup of $K_{N,\C}$.

For $N=4$ the condition $m=0$ means that the two quadratic forms are proportional, and $SL(2,\C)$ contains such a subgroup. Here $m$ is linear in the
fifteen minors of size two of $\varphi$, seen as a $2\times6$ matrix, and determines them. So $X_4$ is the cone over $\mathrm{Gr}(2,6)$.

For $N=5$ let $\Pi\subset M^*$ be the span of the vectors $\pi(x)$. If $m=0$, then by \eqref{eq:quinticidentity} every $\varphi(x)$, as an alternating form on $M^*$,
vanishes on $\Pi\times\Pi$. Since $\varphi(x)\pi(x)=0$ as well, all $\varphi(x)$ lie in one of the following subspaces of
$\Lambda^2M$, where $L\subset M$ is the annihilator of $\Pi$. The last column gives the weights on $M$ of a subgroup of $SL(5,\C)$ that has only positive weights on the subspace,
and so contracts $\varphi$ to zero.
\begin{equation}
\label{eq:nullcone}
\renewcommand{\arraystretch}{1.2}
\begin{array}{c|l|l}
\dim\Pi & \text{subspace} & \text{weights} \\ \hline
0 & v\wedge M,\ v\in M & (4,-1,-1,-1,-1) \\
0 & \Lambda^2U,\ U\subset M,\ \dim U=3 & (2,2,2,-3,-3) \\
1 & \Lambda^2L & (1,1,1,1,-4) \\
2 & \Lambda^2L+w\wedge M,\ w\in L & (6,1,1,-4,-4) \\
3 & L\wedge M & (3,3,-2,-2,-2)
\end{array}
\end{equation}
For $\dim\Pi=0$ all $\varphi(x)$ have rank at most two, which gives the first two rows. For $\dim\Pi=2$ the form $\varphi(x)$ defines a map $\Pi\to L$ whose
kernel contains $\pi(x)$. These maps have rank at most one, and no common kernel since the $\pi(x)$ span $\Pi$, so they have a common
image, spanned by $w$. The dimension of $\Pi$ cannot be larger than three, because a form of rank four does not vanish on a larger subspace.

\subsection{The discriminant}
\label{app:discriminant}
The complement of the open orbit is the zero locus of one polynomial in the tensor, the discriminant \cite{BSW}
\begin{equation}
\label{eq:discriminant}
\Delta(\varphi)\;=\;\det\nolimits_V\beta .
\end{equation}
It is the determinant of the trace form up to a constant, and vanishes exactly where the algebra has a non-zero nilpotent element. Its degree is $1,4,12,40$ for $N=2,3,4,5$, the number of components of the tensor. Under $G_{N,\C}$ it is multiplied by
$(\det g)^{-2}$, so by itself only its zero locus is gauge invariant.

For $N\le4$ there is no $SU(4)$ singlet among the gauge-invariant polynomials other than the constants, because $\dim V\le3$. For $N=5$ the first one has R-charge
four. It is the square of the volume of the simplex spanned by the five membranes,
\begin{equation}
\label{eq:volumesquared}
\det\big(x^1-x^5,\dots,x^4-x^5\big)^2\;=\;5^5\,\Delta(\varphi)\,(\det Q)^2 ,
\end{equation}
where $x^\alpha\in\C^4$ is the position of the membrane $\alpha$ and $Q$ is the $4\times4$ matrix with columns $Q_1,\dots,Q_4$.

\subsection{Beyond five}
\label{app:whyfive}
The list \eqref{eq:parametrisations} ends at $N=5$, and the equations of the points suggest why.
The equations of $N$ general points in a projective space of dimension $N-2$ have a resolution of length $N-2$, whose terms have ranks \cite{LVW}
\begin{equation}
\label{eq:betti}
N=3:\ 1 ;\qquad N=4:\ 2,\,1 ;\qquad N=5:\ 5,\,5,\,1 ;\qquad N=6:\ 9,\,16,\,9,\,1 ,
\end{equation}
where the numbers count the equations, the relations among them, and so on. For $N=3$ and $N=4$ the equations can be chosen freely. For $N=5$ the
five quadrics are not free, but they are the Pfaffians of one alternating matrix, which is free: this is the structure
theorem of Buchsbaum and Eisenbud for codimension three \cite{BuchsbaumEisenbud} (see also \cite{Reid}). For six points, of codimension four, the known structure
theorem \cite{Reid} does not give the equations in terms of a tensor on which there is no condition, and whether families of algebras of rank six have
a simple parametrisation is open \cite{LVW}.

The exceptional Lie algebras give another indication. The spaces of tensors for $N=3,4,5$ are, up to duals, the parts of degree one in certain
gradings of three of them by the integers \cite{GrossVinberg},
\begin{equation}
\label{eq:exceptional}
\mathfrak g_2:\ \Sym^3(\rep2) ,\qquad
\mathfrak f_4:\ \Sym^2(\rep3)\otimes\rep2 ,\qquad
\mathfrak e_8:\ \rep4\otimes\Lambda^2(\rep5) .
\end{equation}
The groups of degree zero are the complexified gauge groups $G_{N,\C}$, and the stabilisers of a general element are $S_3$, $S_4$ and $S_5$. We know of no further case with $S_6$.
\section{Monopole operators}
\label{app:monopoles}

In \cref{sec:monopoles} the charges of $V_\pm$ were found for every $N$ from the geometry of $X_N$. Here we compute them directly for the theories of
\cref{tab:theories}, from the weights of \cref{sec:general,sec:content}, and compare $V_\pm$ with the other bare monopole operators.

\paragraph{The R-charge.}
Let $A_Q$, $A_\varphi$ and $A_{\mathrm{root}}$ be the sums of $|\rho(m_+)|$ over the weights of the four $Q_i$, over those of the tensor, and over the roots. For the fluxes
\eqref{eq:fluxes} they are
\begin{equation}
\label{eq:sums}
\renewcommand{\arraystretch}{1.2}
\begin{array}{c|cccc}
N & 2 & 3 & 4 & 5\\ \hline
A_Q & 4 & 4 & 4 & 4\\
A_\varphi & 2 & 4 & 8 & 20\\
A_{\mathrm{root}} & 0 & 2 & 6 & 18
\end{array}
\end{equation}
With the tensor neutral under the R-symmetry, as in \cref{sec:monopoles}, the R-charge \eqref{eq:monopolecharges} is
\begin{equation}
\label{eq:RfromSums}
R[V_\pm]\;=\;\tfrac12A_Q\big(1-\tfrac r2\big)+\tfrac12\big(A_\varphi-A_{\mathrm{root}}\big)\;=\;3-r
\end{equation}
in every case, in agreement with \eqref{eq:Rsum}.

\paragraph{The gauge charge.}
For $N=2,3$ the gauge charge was found to vanish in \cref{sec:monopoles}. For $N=4,5$ the $Q_i$ contribute $-2e_1$, and the tensor contributes
$4e_1+2(e_2+e_3)-2(f_1+f_2)$ for $N=4$ and $4e_1+2(e_2+e_3+e_4)-4\sum_cf_c$ for $N=5$. The sum is
\begin{equation}
\label{eq:gaugecharge}
\gamma[V_\pm]\;=\;2\big(\textstyle\sum_a e_a-\sum_c f_c\big)\quad(N=4),\qquad\qquad
\gamma[V_\pm]\;=\;2\big(\textstyle\sum_a e_a-2\sum_c f_c\big)\quad(N=5) .
\end{equation}
Written additively, this is the character $\chi^{-2}$, with $\chi$ as in \eqref{eq:character}, which is trivial on $G_N$. So $V_\pm$ are gauge invariant, under the second factor of the gauge
group as well. Without the determinant conditions they would not be.

\paragraph{The invariants.}
The scalar matrices of the gauge group are, for $N=2,3,4,5$ respectively,
\begin{equation}
\label{eq:centre}
(\lambda),\qquad (\lambda\cdot 1_2),\qquad (\lambda^2\cdot 1_3,\ \lambda^3\cdot 1_2),\qquad (\lambda^5\cdot 1_4,\ \lambda^2\cdot 1_5),
\end{equation}
under which the $Q_i$ and the tensor have charges $(1,-2)$, $(1,-1)$, $(2,-1)$ and $(5,-1)$. This fixes the degrees in the tensor of the invariants
quadratic and cubic in the $Q_i$, which are listed in \eqref{eq:twenty}. They are the traces $\operatorname{tr}Y_iY_j$ and $\operatorname{tr}Y_iY_jY_k$ of \cref{sec:modulispace}.

\paragraph{Other fluxes.}
The absence of a Chern--Simons term is consistent if $\tfrac12\sum_\rho\rho(m)\rho(m')$ is an integer for all fluxes $m,m'$. This holds for each $N$, the
half-integral fluxes of $G_5$ included.

At the value $r=1$ of \eqref{eq:Rconditions}, and with the tensor neutral under the R-symmetry, $R[V_m]$ is at least twice the largest entry of the flux $m$ in absolute value, for every
flux. In each Weyl chamber $R[V_m]$ is a convex function of $m$ and homogeneous of degree one, so this is a finite check, which we have made by
computer. It leaves few fluxes of small R-charge. The only bare monopole operators with $R<4$, gauge invariant or not, are the
identity and $V_\pm$. For $N=5$, without the quotient by $\Z_2$, there would be only the identity.


\begin{thebibliography}{10}

\bibitem{Aharony:2008ug}
Ofer Aharony, Oren Bergman, Daniel~Louis Jafferis, and Juan Maldacena.
\newblock {$\mathcal N=6$} superconformal {C}hern--{S}imons-matter theories,
  {M2}-branes and their gravity duals.
\newblock {\em \href{https://doi.org/10.1088/1126-6708/2008/10/091}{JHEP}},
  10:091, 2008.
\newblock \href{https://arxiv.org/abs/0806.1218}{arXiv:0806.1218}.

\bibitem{Kapustin:2010xq}
Anton Kapustin, Brian Willett, and Itamar Yaakov.
\newblock Nonperturbative tests of three-dimensional dualities.
\newblock {\em \href{https://doi.org/10.1007/JHEP10(2010)013}{JHEP}}, 10:013,
  2010.
\newblock \href{https://arxiv.org/abs/1003.5694}{arXiv:1003.5694}.

\bibitem{Bashkirov:2010kz}
Denis Bashkirov and Anton Kapustin.
\newblock Supersymmetry enhancement by monopole operators.
\newblock {\em \href{https://doi.org/10.1007/JHEP05(2011)015}{JHEP}}, 05:015,
  2011.
\newblock \href{https://arxiv.org/abs/1007.4861}{arXiv:1007.4861}.

\bibitem{Bashkirov:2012rf}
Denis Bashkirov.
\newblock {BLG} theories at low values of {C}hern--{S}imons coupling, 2012.
\newblock \href{https://arxiv.org/abs/1211.4887}{arXiv:1211.4887}.

\bibitem{Bagger:2007jr}
Jonathan Bagger and Neil Lambert.
\newblock Gauge symmetry and supersymmetry of multiple {M2}-branes.
\newblock {\em \href{https://doi.org/10.1103/PhysRevD.77.065008}{Phys. Rev.
  D}}, 77:065008, 2008.
\newblock \href{https://arxiv.org/abs/0711.0955}{arXiv:0711.0955}.

\bibitem{Gustavsson:2007vu}
Andreas Gustavsson.
\newblock Algebraic structures on parallel {M2}-branes.
\newblock {\em \href{https://doi.org/10.1016/j.nuclphysb.2008.11.014}{Nucl.
  Phys. B}}, 811:66--76, 2009.
\newblock \href{https://arxiv.org/abs/0709.1260}{arXiv:0709.1260}.

\bibitem{Agmon:2017lga}
Nathan~B. Agmon, Shai~M. Chester, and Silviu~S. Pufu.
\newblock A new duality between {$\mathcal N=8$} superconformal field theories
  in three dimensions.
\newblock {\em \href{https://doi.org/10.1007/JHEP06(2018)005}{JHEP}}, 06:005,
  2018.
\newblock \href{https://arxiv.org/abs/1708.07861}{arXiv:1708.07861}.

\bibitem{Domokos}
M.~Domokos.
\newblock Vector invariants of a class of pseudo-reflection groups and
  multisymmetric syzygies.
\newblock {\em \href{https://doi.org/10.5802/jolt.565}{J. Lie Theory}},
  19(3):507--525, 2009.
\newblock \href{https://arxiv.org/abs/0706.2154}{arXiv:0706.2154}.

\bibitem{Poonen}
Bjorn Poonen.
\newblock The moduli space of commutative algebras of finite rank.
\newblock {\em \href{https://doi.org/10.4171/JEMS/131}{J. Eur. Math. Soc.}},
  10(3):817--836, 2008.
\newblock \href{https://arxiv.org/abs/math/0608491}{arXiv:math/0608491}.

\bibitem{Pantev:2005wj}
Tony Pantev and Eric Sharpe.
\newblock String compactifications on {C}alabi--{Y}au stacks.
\newblock {\em \href{https://doi.org/10.1016/j.nuclphysb.2005.10.035}{Nucl.
  Phys. B}}, 733:233--296, 2006.
\newblock \href{https://arxiv.org/abs/hep-th/0502044}{arXiv:hep-th/0502044}.

\bibitem{Pantev:2005zs}
Tony Pantev and Eric Sharpe.
\newblock {GLSM}'s for gerbes (and other toric stacks).
\newblock {\em \href{https://doi.org/10.4310/ATMP.2006.v10.n1.a4}{Adv. Theor.
  Math. Phys.}}, 10:77--121, 2006.
\newblock \href{https://arxiv.org/abs/hep-th/0502053}{arXiv:hep-th/0502053}.

\bibitem{Imamura:2011su}
Yosuke Imamura and Shuichi Yokoyama.
\newblock Index for three dimensional superconformal field theories with
  general {R}-charge assignments.
\newblock {\em \href{https://doi.org/10.1007/JHEP04(2011)007}{JHEP}}, 04:007,
  2011.
\newblock \href{https://arxiv.org/abs/1101.0557}{arXiv:1101.0557}.

\bibitem{Kapustin:2011jm}
Anton Kapustin and Brian Willett.
\newblock Generalized superconformal index for three dimensional field
  theories, 2011.
\newblock \href{https://arxiv.org/abs/1106.2484}{arXiv:1106.2484}.

\bibitem{Aharony:1997bx}
Ofer Aharony, Amihay Hanany, Kenneth Intriligator, Nathan Seiberg, and
  Matthew~J. Strassler.
\newblock Aspects of {$\mathcal N=2$} supersymmetric gauge theories in three
  dimensions.
\newblock {\em \href{https://doi.org/10.1016/S0550-3213(97)00323-4}{Nucl. Phys.
  B}}, 499:67--99, 1997.
\newblock \href{https://arxiv.org/abs/hep-th/9703110}{arXiv:hep-th/9703110}.

\bibitem{Benini:2017dud}
Francesco Benini, Sergio Benvenuti, and Sara Pasquetti.
\newblock {SUSY} monopole potentials in 2+1 dimensions.
\newblock {\em \href{https://doi.org/10.1007/JHEP08(2017)086}{JHEP}}, 08:086,
  2017.
\newblock \href{https://arxiv.org/abs/1703.08460}{arXiv:1703.08460}.

\bibitem{Agmon:2019imm}
Nathan~B. Agmon, Shai~M. Chester, and Silviu~S. Pufu.
\newblock The {M}-theory archipelago.
\newblock {\em \href{https://doi.org/10.1007/JHEP02(2020)010}{JHEP}}, 02:010,
  2020.
\newblock \href{https://arxiv.org/abs/1907.13222}{arXiv:1907.13222}.

\bibitem{Dimofte:2011py}
Tudor Dimofte, Davide Gaiotto, and Sergei Gukov.
\newblock 3-manifolds and 3d indices.
\newblock {\em \href{https://doi.org/10.4310/ATMP.2013.v17.n5.a3}{Adv. Theor.
  Math. Phys.}}, 17(5):975--1076, 2013.
\newblock \href{https://arxiv.org/abs/1112.5179}{arXiv:1112.5179}.

\bibitem{Razamat:2016gzx}
Shlomo~S. Razamat and Gabi Zafrir.
\newblock Exceptionally simple exceptional models.
\newblock {\em \href{https://doi.org/10.1007/JHEP11(2016)061}{JHEP}}, 11:061,
  2016.
\newblock \href{https://arxiv.org/abs/1609.02089}{arXiv:1609.02089}.

\bibitem{Beratto:2020qyk}
Emanuele Beratto, Noppadol Mekareeya, and Matteo Sacchi.
\newblock Marginal operators and supersymmetry enhancement in 3d {$S$}-fold
  {SCFT}s.
\newblock {\em \href{https://doi.org/10.1007/JHEP12(2020)017}{JHEP}}, 12:017,
  2020.
\newblock \href{https://arxiv.org/abs/2009.10123}{arXiv:2009.10123}.

\bibitem{Gang:2011xp}
Dongmin Gang, Eunkyung Koh, Kimyeong Lee, and Jaemo Park.
\newblock {ABCD} of 3d {$\mathcal N=8$} and 4 superconformal field theories,
  2011.
\newblock \href{https://arxiv.org/abs/1108.3647}{arXiv:1108.3647}.

\bibitem{Kim:2009wb}
Seok Kim.
\newblock The complete superconformal index for {$\mathcal N=6$}
  {C}hern--{S}imons theory.
\newblock {\em \href{https://doi.org/10.1016/j.nuclphysb.2009.06.025}{Nucl.
  Phys. B}}, 821:241--284, 2009.
\newblock [Erratum:
  \href{https://doi.org/10.1016/j.nuclphysb.2012.07.015}{Nucl. Phys. B}
  864:884, 2012]. \href{https://arxiv.org/abs/0903.4172}{arXiv:0903.4172}.

\bibitem{Hayashi:2022ldo}
Hirotaka Hayashi, Tomoki Nosaka, and Tadashi Okazaki.
\newblock Dualities and flavored indices of {M2}-brane {SCFTs}.
\newblock {\em \href{https://doi.org/10.1007/JHEP10(2022)023}{JHEP}}, 10:023,
  2022.
\newblock \href{https://arxiv.org/abs/2206.05362}{arXiv:2206.05362}.

\bibitem{Lin:2004nb}
Hai Lin, Oleg Lunin, and Juan Maldacena.
\newblock Bubbling {AdS} space and 1/2 {BPS} geometries.
\newblock {\em \href{https://doi.org/10.1088/1126-6708/2004/10/025}{JHEP}},
  10:025, 2004.
\newblock \href{https://arxiv.org/abs/hep-th/0409174}{arXiv:hep-th/0409174}.

\bibitem{Gomis:2008vc}
Jaume Gomis, Diego Rodr{\'\i}guez-G{\'o}mez, Mark Van~Raamsdonk, and Herman
  Verlinde.
\newblock A massive study of {M2}-brane proposals.
\newblock {\em \href{https://doi.org/10.1088/1126-6708/2008/09/113}{JHEP}},
  09:113, 2008.
\newblock \href{https://arxiv.org/abs/0807.1074}{arXiv:0807.1074}.

\bibitem{Kim:2010mr}
Hee-Cheol Kim and Seok Kim.
\newblock Supersymmetric vacua of mass-deformed {M2}-brane theory.
\newblock {\em \href{https://doi.org/10.1016/j.nuclphysb.2010.06.002}{Nucl.
  Phys. B}}, 839:96--111, 2010.
\newblock \href{https://arxiv.org/abs/1001.3153}{arXiv:1001.3153}.

\bibitem{Intriligator:2013lca}
Kenneth Intriligator and Nathan Seiberg.
\newblock Aspects of 3d {$\mathcal N=2$} {C}hern--{S}imons-matter theories.
\newblock {\em \href{https://doi.org/10.1007/JHEP07(2013)079}{JHEP}}, 07:079,
  2013.
\newblock \href{https://arxiv.org/abs/1305.1633}{arXiv:1305.1633}.

\bibitem{Peng:2026udd}
Cheng Peng, Xuao Zhang, and Ziruo Zhang.
\newblock Mapping {AdS$_4$} quantum gravity via the {B}ethe ansatz formula,
  2026.
\newblock \href{https://arxiv.org/abs/2610.27097}{arXiv:2610.27097}.

\bibitem{Faedo:2026hbo}
Federico Faedo, Kimyeong Lee, Jun Nian, Alessia Segati, and Wenni Zheng.
\newblock Topologically twisted index for {ABJM} theory at finite {$N$}, 2026.
\newblock \href{https://arxiv.org/abs/2612.24878}{arXiv:2612.24878}.

\bibitem{Closset:2017zgf}
Cyril Closset, Heeyeon Kim, and Brian Willett.
\newblock Supersymmetric partition functions and the three-dimensional
  {A}-twist.
\newblock {\em \href{https://doi.org/10.1007/JHEP03(2017)074}{JHEP}}, 03:074,
  2017.
\newblock \href{https://arxiv.org/abs/1701.03171}{arXiv:1701.03171}.

\bibitem{Benizri:2024mpx}
Lior Benizri and Jan Troost.
\newblock Symmetric group gauge theories and simple gauge/string dualities.
\newblock {\em \href{https://doi.org/10.1088/1751-8121/ad92ce}{J. Phys. A}},
  57(50):505401, 2024.
\newblock \href{https://arxiv.org/abs/2404.12543}{arXiv:2404.12543}.

\bibitem{Kollar}
J{\'a}nos Koll{\'a}r.
\newblock Resolution of singularities -- {S}eattle lecture, 2005.
\newblock \href{https://arxiv.org/abs/math/0508332}{arXiv:math/0508332}.

\bibitem{DeloneFaddeev}
B.~N. Delone and D.~K. Faddeev.
\newblock {\em The theory of irrationalities of the third degree}, volume~10 of
  {\em Translations of Mathematical Monographs}.
\newblock American Mathematical Society, 1964.

\bibitem{BhargavaIII}
Manjul Bhargava.
\newblock Higher composition laws {III}: The parametrization of quartic rings.
\newblock {\em Ann. of Math. (2)}, 159(3):1329--1360, 2004.

\bibitem{BhargavaIV}
Manjul Bhargava.
\newblock Higher composition laws {IV}: The parametrization of quintic rings.
\newblock {\em Ann. of Math. (2)}, 167(1):53--94, 2008.

\bibitem{BST}
Manjul Bhargava, Arul Shankar, and Jacob Tsimerman.
\newblock On the {D}avenport--{H}eilbronn theorems and second order terms.
\newblock {\em \href{https://doi.org/10.1007/s00222-012-0433-0}{Invent.
  Math.}}, 193(2):439--499, 2013.
\newblock \href{https://arxiv.org/abs/1005.0672}{arXiv:1005.0672}.

\bibitem{WoodQuartic}
Melanie~Matchett Wood.
\newblock Parametrizing quartic algebras over an arbitrary base.
\newblock {\em \href{https://doi.org/10.2140/ant.2011.5.1069}{Algebra Number
  Theory}}, 5(8):1069--1094, 2011.
\newblock \href{https://arxiv.org/abs/1007.5503}{arXiv:1007.5503}.

\bibitem{ODorney}
Evan~M. O'Dorney.
\newblock Quintic rings over {D}edekind domains and their sextic resolvents.
\newblock {\em \href{https://doi.org/10.1007/s40993-022-00343-8}{Res. Number
  Theory}}, 8:46, 2022.
\newblock \href{https://arxiv.org/abs/1511.03162}{arXiv:1511.03162}.

\bibitem{BhargavaQuintic}
Manjul Bhargava.
\newblock The density of discriminants of quintic rings and fields.
\newblock {\em \href{https://doi.org/10.4007/annals.2010.172.1559}{Ann. of
  Math. (2)}}, 172(3):1559--1591, 2010.
\newblock \href{https://arxiv.org/abs/1005.5578}{arXiv:1005.5578}.

\bibitem{LVW}
Aaron Landesman, Ravi Vakil, and Melanie~Matchett Wood.
\newblock Low degree {H}urwitz stacks in the {G}rothendieck ring.
\newblock {\em \href{https://doi.org/10.1112/S0010437X24007206}{Compos.
  Math.}}, 160(8):1784--1849, 2024.
\newblock [Corrigendum: Compos. Math. 161(12):3459, 2025].
  \href{https://arxiv.org/abs/2203.01840}{arXiv:2203.01840}.

\bibitem{BSW}
Manjul Bhargava, Arul Shankar, and Xiaoheng Wang.
\newblock Geometry-of-numbers methods over global fields {I}: Prehomogeneous
  vector spaces, 2026.
\newblock \href{https://arxiv.org/abs/1512.03035v2}{arXiv:1512.03035v2}.

\bibitem{BuchsbaumEisenbud}
David~A. Buchsbaum and David Eisenbud.
\newblock Algebra structures for finite free resolutions, and some structure
  theorems for ideals of codimension 3.
\newblock {\em Amer. J. Math.}, 99(3):447--485, 1977.

\bibitem{Reid}
Miles Reid.
\newblock Gorenstein in codimension 4 -- the general structure theory.
\newblock In {\em Algebraic Geometry in East Asia, Taipei 2011}, volume~65 of
  {\em Adv. Stud. Pure Math.}, pages 201--227. Math. Soc. Japan, 2015.
\newblock \href{https://arxiv.org/abs/1304.5248}{arXiv:1304.5248}.

\bibitem{GrossVinberg}
Benedict~H. Gross.
\newblock On {B}hargava's representations and {V}inberg's invariant theory.
\newblock In {\em Frontiers of Mathematical Sciences}, pages 317--321.
  International Press, 2011.

\end{thebibliography}
\end{document}